\documentclass[preprint,3p,12pt]{elsarticle}
\usepackage{amsmath}
\usepackage[T1]{fontenc}
\usepackage{newtxtext}
\usepackage{newtxmath}
\usepackage{bm}
\usepackage{graphicx}
\usepackage{booktabs}
\usepackage{placeins}
\usepackage{float}
\usepackage{hyperref}
\hypersetup{pdfauthor={Xingjian Gao and Xing Ji}}
\newcommand{\ud}{\mathrm{d}}
\begin{document}
\begin{frontmatter}
\title{A three-dimensional gas-kinetic scheme for hypersonic flows in thermochemical nonequilibrium}
\author[XJTU]{Xingjian Gao}
\author[XJTU]{Xing Ji\corref{cor1}}
\ead{jixing@xjtu.edu.cn}
\address[XJTU]{Shaanxi Key Laboratory of Environment and Control for Flight Vehicle, State Key Laboratory for Strength and Vibration of Mechanical Structures, School of Aerospace Engineering, Xi'an Jiaotong University, Xi'an, China}
\cortext[cor1]{Corresponding author}
\begin{abstract}
We develop a three-dimensional reactive two-temperature gas-kinetic scheme (R2T-GKS) for hypersonic flows in thermochemical nonequilibrium. The scheme couples finite-rate air chemistry, vibrational relaxation and species transport. The finite-volume update advances the mass and momentum of each of five neutral species and two mixture energies, total and vibrational--electronic. Moments of reconstructed species distributions give the interface fluxes, including the enthalpy carried by diffusion. We derive the interspecies drag coefficients from binary diffusivities to recover Stefan--Maxwell diffusion in smooth, nonreacting flows with fast mechanical relaxation. A catalytic kinetic wall boundary condition redistributes the incident mass among the emitted species according to the prescribed catalytic efficiencies while conserving each element. The incident and emitted distributions also yield the wall heat flux. We verify the source terms in a homogeneous reactor. In a smooth periodic diffusion test on 128 cells, the diffusion fluxes differ from an independent Stefan--Maxwell solution by 0.163\% in the relative \(L_2\) norm. In a linearized steady diffusion test with constant drag, the corrected interface flux removes a uniform bias in the species mass flux. For the HEG 627 cylinder, full catalysis increases near-stagnation heating by 10.85\% relative to a non-catalytic wall. For the ELECTRE blunt cone, we compare the predicted wall heat flux with flight measurements and the bow-shock stand-off distance with published numerical results. For Apollo AS-202, the mean absolute difference from the flight medians at 19 calorimeters is 1.67~kW/m$^2$ over a measured range of 1.22--43.74~kW/m$^2$. Local afterbody heating remains sensitive to mesh resolution and iteration history.
\end{abstract}
\end{frontmatter}

\section{Introduction}
\label{sec:introduction}

Compression across the bow shock of an atmospheric entry vehicle rapidly raises the translational--rotational temperature of the gas. Vibrational excitation and molecular dissociation can continue as the gas travels through the shock layer toward the surface. Two-temperature air models describe this lag using separate translational--rotational and vibrational--electronic temperatures together with finite-rate chemistry~\cite{Park1989,GnoffoGuptaShinn1989}. Both the thermal and chemical states of the gas affect surface heating. Temperature gradients drive heat conduction, and diffusing species carry enthalpy. At a catalytic surface, recombination of the arriving dissociation products changes the net enthalpy flux into the wall~\cite{FayRiddell1958,YangPark2019Catalysis}.

The gas-kinetic scheme (GKS) constructs finite-volume fluxes from moments of a gas distribution that evolves locally at each cell face~\cite{Xu2001}. Our earlier two-temperature GKS modeled vibrational relaxation behind hypersonic shocks~\cite{Gao2025}. We subsequently extended it to three dimensions and introduced a kinetic wall boundary condition~\cite{GaoGKBCSubmitted}. Both formulations assumed frozen composition. In reacting air, dissociation changes the enthalpy carried by each unit of mass transported through the shock layer. At a catalytic wall, atoms can arrive and molecules leave, transferring energy even when the net mass flux vanishes. The extension to reacting air must therefore account for species mass and energy transport consistently at both interior faces and solid surfaces.

Kinetic methods have treated chemical reactions at several levels of description. Lian and Xu~\cite{LianXu2000Multimaterial} coupled separate Bhatnagar--Gross--Krook (BGK) distributions through momentum and energy exchange and applied their GKS to simplified detonation chemistry. In the reactive unified gas-kinetic scheme of Wei et al.~\cite{Wei2024UGKS}, an exchange step updates the species distributions and their moments after transport and relaxation within each species. Cao et al.~\cite{Cao2026ReactiveUGKWP} incorporated macroscopic rates for an elementary reaction into a wave--particle update. Wu et al.~\cite{Wu2024ReactiveGKUA} included internal excitation, dissociation and recombination in a Boltzmann model solved with a gas-kinetic unified algorithm. For the entry flows considered here, we advance only macroscopic moments in each cell and reconstruct species distributions locally to evaluate fluxes analytically.

A key choice in this extension is how to determine the flux of each species. Conventional reacting Navier--Stokes solvers evolve mixture momentum and obtain species diffusion fluxes from the Stefan--Maxwell equations or approximate constitutive relations~\cite{GnoffoGuptaShinn1989,SuttonGnoffo1998}. We evolve the species momenta, so the diffusion flux follows from the velocity relative to the mass average, \(\bm J_s=\rho_s(\bm U_s-\bm U)\). Partial-pressure gradients and interspecies drag govern the evolution of these relative velocities. For smooth, nonreacting flows in which momentum exchange is fast compared with the flow time, the leading balance should recover Stefan--Maxwell diffusion~\cite{BotheDreyer2015,Huo2019HighFriction}. This limit provides a criterion for choosing the drag coefficients and a test of the resulting transport model.

We develop a three-dimensional reactive two-temperature gas-kinetic scheme (R2T-GKS) for five neutral air species. The species share two temperatures determined from the mixture total and vibrational--electronic energies. We relate pairwise drag to binary diffusion coefficients obtained from collision integrals~\cite{Wright2005Collision,Maier2021} and derive the conditions for the Stefan--Maxwell limit. At interior faces, the energy moments of the species distributions include the enthalpy transported by diffusion. We extend the kinetic wall boundary condition to account for surface catalysis. The prescribed catalytic efficiencies and elemental conservation determine the mass flux of each emitted species. We evaluate wall heating from the incident and emitted distributions. A multicolor implicit iteration couples the fluxes to interspecies momentum exchange, finite-rate chemistry and vibrational relaxation in steady calculations.

We first check the chemical and vibrational source terms in a homogeneous reactor and compare the computed fluxes in a periodic diffusion problem with an independent Stefan--Maxwell solution. A steady binary diffusion test isolates the effect of the interface time predictor on the mass flux. We then examine three hypersonic flows. The HEG shot 627 cylinder provides measured pressures and heat fluxes~\cite{Karl2003}. Calculations on the same mesh with fully catalytic and non-catalytic walls separate the contributions to the change in heating. For the ELECTRE blunt cone, we compare wall heating with flight measurements and the predictions of Hao et al.~\cite{Muylaert1992Electre,Hao2016Reentry}. Along the stagnation line, we examine thermal relaxation and compare the bow-shock stand-off distance with the Navier--Stokes results of Wang et al.~\cite{Wang2017Electre}. Finally, the Apollo AS-202 case tests the method in a three-dimensional separated flow, with flight measurements at 19 calorimeters for comparison~\cite{Wright2006Apollo}.

\section{Reactive multi-fluid model and governing equations}

R2T-GKS extends the non-reacting three-dimensional two-temperature scheme~\cite{Gao2025,GaoGKBCSubmitted} to neutral air. The five species have independent momenta and share a translational--rotational temperature \(T_{\mathrm{tr}}\) and a vibrational--bound-electronic temperature \(T_{\mathrm{ve}}\). We formulate the species kinetic balances first and take their moments to obtain the equations advanced by the finite-volume scheme.

\subsection{Species kinetic equation and two-temperature state}

Following the intermediate-equilibrium construction of multi-temperature GKS~\cite{Xu2008-2T,Gao2025}, we write the kinetic balance for the mass distribution \(f_s\) of each species as
\begin{equation}\label{eq:air5_kinetic}
 \frac{\partial f_s}{\partial t}+\bm u\cdot\frac{\partial f_s}{\partial\bm x}
 =\frac{g_s-f_s}{\tau}
  +Q_s^{\rm mech}+Q_s^{\rm chem}+Q_s^{\rm VT}.
\end{equation}
Here \(\bm u\) is the molecular velocity and \(g_s\) is the two-temperature Maxwellian at the species density and velocity and the two shared temperatures. The common BGK relaxation time \(\tau=\mu_{\rm mix}/p\) sets the transport coefficients in Eq.~\eqref{eq:air5_coefficient_chain}. The three exchange terms describe interspecies momentum transfer, chemical conversion and vibrational--translational relaxation. We prescribe the moments of these terms that enter the cell balances. The finite-volume solver reconstructs \(f_s\) locally for transport and evolves only the following macroscopic state.

For \(s\in S_{\mathrm{sp}}=\{\mathrm{N_2,O_2,NO,N,O}\}\), let \(\rho_s\), \(\bm U_s\), \(M_s\) and \(R_s=R_u/M_s\) denote the density, velocity, molar mass, and gas constant. The 22 conservative variables and partial pressures are
\begin{equation}\label{eq:air5_state}
 \bm W=(\{\rho_s\},\{\rho_s\bm U_s\},\rho E,\rho E_{\mathrm{ve}})^T,\qquad
 p=\sum_s p_s,\qquad p_s=\rho_s R_s T_{\mathrm{tr}}.
\end{equation}
The shared total energy includes the kinetic energy of every species and the chemical reference energies. With \(e_s\) and \(h_s\) the full internal energy and enthalpy per unit species mass,
\begin{align}\label{eq:air5_energies}
 e_s &= c_{v,\mathrm{tr},s}T_{\mathrm{tr}}+e_{\mathrm{ve},s}(T_{\mathrm{ve}})+e_{{\rm ref},s},
 & h_s &= e_s+p_s/\rho_s, \nonumber\\
 \rho E &=\sum_s\rho_s\bigl(e_s+\tfrac12|\bm U_s|^2\bigr),
 & \rho E_{\mathrm{ve}} &= \sum_s\rho_s e_{\mathrm{ve},s}(T_{\mathrm{ve}}).
\end{align}
Here \(\rho=\sum_s\rho_s\) and \(c_{v,\mathrm{tr},s}=(3+K_{r,s})R_s/2\), with \(K_{r,s}=2\) for the diatomic species in \(S_{\mathrm{mol}}=\{\mathrm{N_2,O_2,NO}\}\) and zero for atoms. We invert the modal energy relation in Eq.~\eqref{eq:air5_energies} for \(T_{\mathrm{ve}}\). The remaining energy determines the translational--rotational temperature,
\[
 T_{\mathrm{tr}}=
 \frac{\rho E-\rho E_{\mathrm{ve}}-
       \sum_s\rho_s\bigl(\tfrac12|\bm U_s|^2+e_{{\rm ref},s}\bigr)}
      {\sum_s\rho_s c_{v,\mathrm{tr},s}} .
\]

The two-temperature Maxwellian in Eq.~\eqref{eq:air5_kinetic} takes the form
\begin{equation}\label{eq:air5_maxwellian}
\begin{aligned}
 g_s={}&\rho_s
 \left(\frac{\lambda_{\rm tr,s}}{\pi}\right)^{(3+K_{r,s})/2}
 \left(\frac{\lambda_{\rm ve,s}}{\pi}\right)^{K_{\rm ve,s}/2}\\
 &\times\exp\!\left[-\lambda_{\rm tr,s}
 \bigl(|\bm u-\bm U_s|^2+|\bm\xi_r|^2\bigr)
 -\lambda_{\rm ve,s}|\bm\xi_{\rm ve,s}|^2\right].
\end{aligned}
\end{equation}
Here \(\lambda_{m,s}=1/(2R_sT_m)\) for \(m=\mathrm{tr},\mathrm{ve}\), and \(\bm\xi_r\) and \(\bm\xi_{\rm ve,s}\) represent rotation and vibrational--electronic excitation, respectively. We choose \(K_{\rm ve,s}=2e_{\rm ve,s}(T_{\rm ve})/(R_sT_{\rm ve})\) to reproduce the mean vibrational--electronic energy. This effective number of degrees of freedom can be nonintegral. We evaluate the corresponding moments analytically as described in \ref{sec:kinetic_moments}.

We follow Gupta et al.~\cite{Gupta1990} in blending the heat-capacity fits across temperature intervals. We assign the nonnegative excess over the translational--rotational heat capacity to the vibrational--electronic mode, including bound electronic excitation in atoms. The model excludes ions and free electrons. \ref{sec:gupta_candidate} gives the energy split and the consistent evaluation of equilibrium constants.

\subsection{Governing balances and transport closure}

Let \(\bm \sigma_s\) be the viscous stress of species \(s\) and let \(\bm q_{\mathrm{tr},s}\) and \(\bm q_{\mathrm{ve},s}\) be the conductive heat fluxes relative to \(\bm U_s\), with the Fourier sign convention. Write \(E_s=e_s+|\bm U_s|^2/2\) and \(\bm q_s=\bm q_{\mathrm{tr},s}+\bm q_{\mathrm{ve},s}\). Taking the mass and momentum moments of Eq.~\eqref{eq:air5_kinetic} for each species and summing its total- and modal-energy moments over species gives the balances below. The total-energy weight includes \(e_{{\rm ref},s}\) per unit species mass. The Maxwellians match the mass and momentum of each species and the two energy sums. Consequently, the common \(\tau\) makes the BGK contribution vanish in all 22 balances. Individual species energies are determined by the shared temperatures and need not be separately invariant. With the smooth first-order Chapman--Enskog (CE) fluxes and the heat-conduction closure specified below, the equations read
\begin{align}\label{eq:air5_macro}
 \frac{\partial\rho_s}{\partial t}+\nabla\!\cdot(\rho_s\bm U_s)
   &=\dot\omega_s, \nonumber\\
 \frac{\partial (\rho_s\bm U_s)}{\partial t}+\nabla\!\cdot
       (\rho_s\bm U_s\otimes\bm U_s+p_s\bm I-\bm\sigma_s)
   &=\bm M_s^{\rm mech}+\bm M_s^{\rm chem},\nonumber\\
 \frac{\partial (\rho E)}{\partial t}+\nabla\!\cdot\sum_s
       [(\rho_s E_s+p_s)\bm U_s-\bm\sigma_s\bm U_s+\bm q_s]
   &=0,\nonumber\\
 \frac{\partial (\rho E_{\mathrm{ve}})}{\partial t}+\nabla\!\cdot\sum_s
       [\rho_s e_{\mathrm{ve},s}\bm U_s+\bm q_{\mathrm{ve},s}]
   &=\Omega_{\mathrm{ve}}^{\rm VT}+\Omega_{\mathrm{ve}}^{\rm chem}.
\end{align}
Denote by \(\mathcal{P}\) the same moment operation, in the state ordering of Eq.~\eqref{eq:air5_state}. The exchange closures used here are
\begin{equation}\label{eq:air5_source_moments}
\begin{aligned}
 \bm S^{\rm mech}=\mathcal{P}Q^{\rm mech}  &= (\{0\},\{\bm M_s^{\rm mech}\},0,0)^T,\\
 \bm S^{\rm chem}=\mathcal{P}Q^{\rm chem} &= (\{\dot\omega_s\},\{\bm M_s^{\rm chem}\},0,\Omega_{\mathrm{ve}}^{\rm chem})^T,\\
 \bm S^{\rm VT}=\mathcal{P}Q^{\rm VT}   &= (\{0\},\{\bm 0\},0,\Omega_{\mathrm{ve}}^{\rm VT})^T .
\end{aligned}
\end{equation}
Here \(Q^\alpha=\{Q_s^\alpha\}_s\). Sections~\ref{sec:air5_chemical_closure} and~\ref{sec:air5_exchange_calibration} specify the entries. Each process conserves mixture total energy with the reference energies included.

The mass flux in Eq.~\eqref{eq:air5_macro} already carries \(\bm J_s=\rho_s(\bm U_s-\bm U)\) relative to the barycentric velocity \(\bm U=\sum_s\rho_s\bm U_s/\rho\). A conventional single-fluid reacting Navier--Stokes (NS) model instead evolves only the mixture momentum and specifies \(\bm J_s\) by a diffusion closure. The mixture-total-energy equation accounts for chemical energy through \(e_{{\rm ref},s}\). Chemistry, drag and VT exchange redistribute the stored energy, and the model omits radiation and external heating.

The Blottner pure-species viscosities \(\mu_s^{\rm pure}(T_{\mathrm{tr}})\) enter the Wilke mixture rule~\cite{Blottner1971,Wilke1950}. The resulting mixture viscosity sets the common physical CE time. The coefficient that multiplies each species stress is then
\begin{equation}\label{eq:air5_coefficient_chain}
 \{\mu_s^{\rm pure}\}\xrightarrow{\rm Wilke}\mu_{\rm mix},\qquad
 \tau=\mu_{\rm mix}/p,\qquad
 \mu_s^{\rm eff}=p_s\tau=X_s\mu_{\rm mix},
 \qquad \sum_s\mu_s^{\rm eff}=\mu_{\rm mix},
\end{equation}
where \(X_s=p_s/p\) is the mole fraction.

In smooth flow, the first-order CE expansion of the uncorrected BGK model gives~\cite{Chapman1970,Xu2001,Xu2005,Gao2025}
\[
 \kappa_{\mathrm{tr},s}^{\rm BGK}=\mu_s^{\rm eff}c_{p,\mathrm{tr},s},\qquad
 \kappa_{\mathrm{ve},s}^{\rm BGK}=\mu_s^{\rm eff}c_{v,\mathrm{ve},s}.
\]
The species heat capacities are evaluated as described in \ref{sec:gupta_candidate}.
The common relaxation time for stress and heat flux implies \(Pr_{\mathrm{tr},s}^{\rm BGK}=1\). We retain the BGK stress and prescribe the target conductivities with Eucken factors \(f_t=5/2\), \(f_r=f_{\mathrm{ve}}=1\)~\cite{Eucken1913,Mason1962}. With \(c_{v,t,s}=3R_s/2\) and \(c_{v,r,s}=K_{r,s}R_s/2\),
\begin{equation}\label{eq:air5_constitutive_link}
\begin{aligned}
 \bm\sigma_s&=\mu_s^{\rm eff}
 \left[\nabla\bm U_s+(\nabla\bm U_s)^T
      -\frac{2}{3+K_{r,s}}(\nabla\!\cdot\bm U_s)\bm I\right],\\
 \bm q_{\mathrm{tr},s}&=-\kappa_{\mathrm{tr},s}\nabla T_{\mathrm{tr}},
 \qquad
 \bm q_{\mathrm{ve},s}=-\kappa_{\mathrm{ve},s}\nabla T_{\mathrm{ve}},\\
 \kappa_{\mathrm{tr},s}&=\mu_s^{\rm eff}(f_t c_{v,t,s}+f_r c_{v,r,s}),
 \qquad
 \kappa_{\mathrm{ve},s}=\kappa_{\mathrm{ve},s}^{\rm BGK}.
\end{aligned}
\end{equation}
The target conductivity sets the translational--rotational Prandtl number,
\[
 Pr_{\mathrm{tr},s}
 =\frac{\mu_s^{\rm eff}c_{p,\mathrm{tr},s}}{\kappa_{\mathrm{tr},s}}
 =\frac{\kappa_{\mathrm{tr},s}^{\rm BGK}}{\kappa_{\mathrm{tr},s}}
 =\begin{cases}
    2/3 & \text{for atoms},\\
    14/19 & \text{for diatomic molecules}.
   \end{cases}
\]
Only the translational--rotational heat flux needs correction (Sec.~\ref{sec:air5_face_flux}, Eq.~\eqref{eq:air5_pr}). Each mixture conductivity is the sum over species. A common velocity gradient recovers the mixture shear viscosity \(\mu_{\rm mix}\). The dilatational term retains its species dependence. VT exchange enters the modal source.

\subsection{Gas-phase chemistry and modal relaxation}
\label{sec:air5_chemical_closure}

The neutral Air5 mechanism takes the forward Arrhenius fits of Gupta et al.'s Table II, reactions 1--6, in SI molar units~\cite{Gupta1990}. The first four channels are third-body dissociation/recombination of \(\mathrm{O_2}\), \(\mathrm{N_2}\) (with a separate \(\mathrm{N_2+N}\) channel), and NO. The last two are the exchanges \(\mathrm{NO+O\rightleftharpoons O_2+N}\) and \(\mathrm{N_2+O\rightleftharpoons NO+N}\). Following the Park-type rule, the forward dissociation rates use \(\sqrt{T_{\mathrm{tr}}T_{\mathrm{ve}}}\), and recombination and both directions of exchange use \(T_{\mathrm{tr}}\)~\cite{Park1989,Gupta1990}. The same caloric model supplies the equilibrium constants. For each reverse rate we evaluate both the forward coefficient and the equilibrium constant at \(T_{\mathrm{tr}}\),
\[
 k_r^b(T_{\mathrm{tr}})=
 \frac{k_r^f(T_{\mathrm{tr}})}{K_{c,r}(T_{\mathrm{tr}})} .
\]
\ref{sec:gupta_candidate} gives the rate parameters and the concentration convention.

Let \(c_s=\rho_s/M_s\) and \(\nu_{sr}'\), \(\nu_{sr}''\) be reactant and product stoichiometric coefficients excluding the unchanged collider. The forward and backward molar rates of progress \(R_r^f\) and \(R_r^b\) give
\begin{equation}\label{eq:air5_progress}
\begin{aligned}
 R_r &= R_r^f-R_r^b
 =c_{M_r}^{\epsilon_r}\!
 \left[k_r^f(T_r^f)\prod_s c_s^{\nu_{sr}'}
       -k_r^b(T_r^b)\prod_s c_s^{\nu_{sr}''}\right],\\
 \dot\omega_s&=M_s\sum_r(\nu_{sr}''-\nu_{sr}')R_r .
\end{aligned}
\end{equation}
where \(\epsilon_r=1\) for third-body channels and zero for exchange. The effective collider concentration \(c_{M_r}=\sum_s\alpha_{sr}c_s\) is used in both directions. Table~\ref{tab:air5_third_body} gives the collider efficiencies \(\alpha_{sr}\). The zero N weight in \(M_2\) assigns N collisions in \(\mathrm{N_2}\) dissociation to the separate channel with \(c_{M_r}=c_N\).

\begin{table}[htbp]
\centering
\small
\caption{Neutral-species third-body efficiencies from Gupta et al., Table I~\cite{Gupta1990}.}
\label{tab:air5_third_body}
\begin{tabular}{@{}lrrrrr@{}}
\toprule
Channel & \(\mathrm{N_2}\) & \(\mathrm{O_2}\) & \(\mathrm{NO}\) & \(\mathrm{N}\) & \(\mathrm{O}\)\\
\midrule
\(\mathrm{O_2+M_1}\) & 2 & 9 & 1 & 1 & 25\\
\(\mathrm{N_2+M_2}\) & 2.5 & 1 & 1 & 0 & 1\\
\(\mathrm{N_2+N}\)   & 0 & 0 & 0 & 1 & 0\\
\(\mathrm{NO+M_3}\)  & 1 & 1 & 20 & 20 & 20\\
\bottomrule
\end{tabular}
\end{table}

For each channel with nonzero net progress, let \(L_{sr}\) and \(P_{sr}\) be the nonnegative mass consumption and production rates derived from \(R_r\). Consumed mass carries its own momentum, and products inherit the mass-centre velocity of the consumed material according to
\begin{equation}\label{eq:air5_chem_momentum}
 \bm M_s^{\rm chem}=\sum_r(P_{sr}\bm U_r^{\rm birth}-L_{sr}\bm U_s),
 \qquad
 \bm U_r^{\rm birth}=\frac{\sum_s L_{sr}\bm U_s}{\sum_s P_{sr}} .
\end{equation}
This conserves reaction momentum because \(\sum_s L_{sr}=\sum_s P_{sr}\). The rate uses the net progress of each channel, so a channel at zero net progress gives zero momentum transfer by this closure.

Landau--Teller relaxation and chemical mass transfer give the two modal source terms,
\begin{align}\label{eq:air5_vib_source}
 \Omega_{\mathrm{ve}}^{\rm VT}&=\sum_{s\in S_{\mathrm{mol}}}\rho_s
 \frac{e_{\mathrm{ve},s}(T_{\mathrm{tr}})-e_{\mathrm{ve},s}(T_{\mathrm{ve}})}{\tau_{v,s}},
 &\Omega_{\mathrm{ve}}^{\rm chem}&=\sum_s e_{\mathrm{ve},s}(T_{\mathrm{ve}})\dot\omega_s.
\end{align}
We average the Millikan--White relaxation frequencies over collision partners with mole-fraction weights~\cite{Millikan1963},
\[
 \frac{1}{\tau_{s,\rm LT}}=\sum_r\frac{X_r}{\tau_{sr,\rm MW}} .
\]
Adding Park's high-temperature correction to \(\tau_{s,\rm LT}\) gives \(\tau_{v,s}\)~\cite{Park1990Book}. The VT sum has molecular terms only. The stored second-mode energy, including the atomic bound-electronic part, enters \(\Omega_{\mathrm{ve}}^{\rm chem}\) through the species specific energies. Section~\ref{sec:verification} tests these source terms in a homogeneous reactor.

\subsection{Interspecies momentum exchange calibrated to Stefan--Maxwell diffusion}
\label{sec:air5_exchange_calibration}

Following Maxwell's description of gas diffusion~\cite{Maxwell1867}, we model interspecies momentum exchange by pairwise drag. The Stefan--Maxwell (SM) relation~\cite{Stefan1871,SuttonGnoffo1998} links the symmetric drag coefficient \(K_{sr}\) to the binary diffusivity \(D_{sr}\),
\begin{equation}\label{eq:air5_drag}
 \bm M_s^{\rm mech}=\sum_{r\ne s}K_{sr}(\bm U_r-\bm U_s),\qquad
 K_{sr}=K_{rs}=\frac{pX_sX_r}{D_{sr}} .
\end{equation}
For Maxwell molecules, the Boltzmann collision operator yields the same linear dependence on relative velocity, as does the mixture BGK model of Andries et al.~\cite{Andries2002}. For air, we adopt this linear closure at finite drift. Section~\ref{sec:air5_single_fluid_relation} derives the SM balance for smooth, nonreacting flow with fast mechanical relaxation~\cite{Huo2019HighFriction}.

Symmetry and \(K_{sr}\geq0\) ensure conservation of mixture momentum and dissipation of relative kinetic energy,
\begin{equation}\label{eq:air5_drag_work}
 \sum_s \bm M_s^{\rm mech}=\bm 0,\qquad
 \sum_s \bm U_s\cdot\bm M_s^{\rm mech}
 =-\sum_{s<r} K_{sr}|\bm U_s-\bm U_r|^2\leq 0 .
\end{equation}
At fixed species densities, total energy and vibrational--electronic energy, this loss increases the translational--rotational internal energy by the same amount.

For ten unlike pairs, we use the Air5 collision-integral fits from SU2-NEMO~\cite{SU2Air5CollisionData,Maier2021} as tabulated by Scalabrin~\cite[Eq.~(2.41) and Table~A.6]{Scalabrin2007}. Wright et al.~\cite{Wright2005Collision} discuss the underlying collision data. We denote the fitted area by \(\overline Q_{sr}^{(1,1)}=\pi\Omega_{sr}^{(1,1)}\) in \(\mathrm{m^2}\). The first Chapman--Enskog approximation gives the binary diffusivity~\cite{Chapman1970,SuttonGnoffo1998},
\begin{equation}\label{eq:air5_ci_diffusion}
 D_{sr}=\frac{3}{16n}
 \sqrt{\frac{2\pi k_B T_{\mathrm{tr}}}{m_{sr}}}\,
 \frac{1}{\overline Q_{sr}^{(1,1)}(T_{\mathrm{tr}})},
 \qquad m_{sr}=\frac{m_sm_r}{m_s+m_r}.
\end{equation}
Here \(m_s=M_s/N_A\) is the particle mass, \(m_{sr}\) the reduced mass and \(n=\sum_s\rho_s/m_s\) the total number density. With molar masses in \(\mathrm{kg/mol}\), we use the SU2-NEMO approximation \(7.1613\times10^{-25}\) for \((3/16)\sqrt{2k_B/(\pi N_A)}\) in SI units. Equation~\eqref{eq:air5_drag} converts each \(D_{sr}\) into the drag coefficient \(K_{sr}\) for momentum exchange. Viscosity and heat conduction follow Eqs.~\eqref{eq:air5_coefficient_chain} and~\eqref{eq:air5_constitutive_link}.

\subsection{Relation to single-fluid reacting Navier--Stokes equations}
\label{sec:air5_single_fluid_relation}

\paragraph{Mixture balances and smooth-flow ordering}
Let \(\bm w_s=\bm U_s-\bm U\), \(Y_s=\rho_s/\rho\), and \(\bm J_s=\rho_s\bm w_s\). The species mass flux is \(\rho Y_s\bm U+\bm J_s\), with \(\sum_s\bm J_s=\bm 0\). Substituting \(\bm U_s=\bm U+\bm w_s\) in Eq.~\eqref{eq:air5_macro} gives the following identities without assuming small relative velocities~\cite{BotheDreyer2015}. The mixture momentum flux and total energy density are
\begin{equation}\label{eq:air5_relative_storage}
\begin{aligned}
 \bm F_{\bm m}&=\rho\bm U\otimes\bm U+p\bm I-\bm\sigma+\bm D,\qquad
 \bm D=\sum_s\rho_s\bm w_s\otimes\bm w_s,\\
 \rho E&=\underbrace{\sum_s\rho_s e_s+\tfrac12\rho|\bm U|^2}_{\rho E_0}
      +\tfrac12\operatorname{tr}\bm D,\qquad
 \operatorname{tr}\bm D=\sum_s\rho_s|\bm w_s|^2 .
\end{aligned}
\end{equation}
Here \(\bm\sigma=\sum_s\bm\sigma_s\). Relative motion contributes the momentum flux \(\bm D\) and the kinetic energy density \(\tfrac12\operatorname{tr}\bm D\), where \(\operatorname{tr}\) denotes the trace. With \(\bm q=\sum_s\bm q_s\), the energy fluxes are
\begin{align}\label{eq:air5_barycentric_energy_flux}
 \bm F_E={}&(\rho E_0+p)\bm U-\bm\sigma\bm U+\bm q+\sum_s h_s\bm J_s \nonumber\\
 &+\tfrac12(\operatorname{tr}\bm D)\bm U+\bm D\bm U
       -\sum_s\bm\sigma_s\bm w_s
       +\tfrac12\sum_s\rho_s|\bm w_s|^2\bm w_s,\nonumber\\
 \bm F_{E_{\mathrm{ve}}}={}&\rho E_{\mathrm{ve}}\bm U+\sum_s e_{\mathrm{ve},s}\bm J_s+\sum_s\bm q_{\mathrm{ve},s}.
\end{align}
In smooth flow, assume that the nondimensional drift velocities and viscous stresses are \(O(\mathrm{Kn})\), where \(\mathrm{Kn}\) is the Knudsen number. The first-order single-fluid NS approximation~\cite{Park1989,Park1990Book,Scalabrin2007} retains the first line of Eq.~\eqref{eq:air5_barycentric_energy_flux}, including enthalpy diffusion. It omits the quadratic drift terms in Eq.~\eqref{eq:air5_relative_storage} and the second line of Eq.~\eqref{eq:air5_barycentric_energy_flux}, where the first three terms are second order and the last is third order. Since \(e_{\mathrm{ve},s}\) contains no kinetic energy, its advective flux splits exactly into mixture advection and modal diffusion. Both descriptions retain \(\sum_s e_{\mathrm{ve},s}\bm J_s\). Agreement to first order requires consistent stress, heat conduction and diffusion closures.

\paragraph{Relative momentum and the Stefan--Maxwell limit}
\label{sec:air5_fast_SM}
Let \(D_t=\partial_t+\bm U\cdot\nabla\) and \(D_t^{(s)}=\partial_t+\bm U_s\cdot\nabla\). Summing the conservative momentum equations in Eq.~\eqref{eq:air5_macro} cancels both mechanical and chemical momentum sources. Mixture mass conservation and Eq.~\eqref{eq:air5_relative_storage} then give
\[
 \rho D_t\bm U=-\nabla p+\nabla\!\cdot\bm\sigma-\nabla\!\cdot\bm D .
\]
We subtract \(\bm U_s\) times the species mass balance from its momentum balance, then subtract \(Y_s\) times the mixture equation. This gives the exact relative momentum balance
\begin{equation}\label{eq:air5_SM_driving_force}
\begin{aligned}
 \nabla p_s-Y_s\nabla p
 ={}&\bm M_s^{\rm mech}
 -\rho_s\bigl(D_t^{(s)}\bm U_s-D_t\bm U\bigr)\\
 &+\nabla\!\cdot\bm\sigma_s-Y_s\nabla\!\cdot\bm\sigma
 +Y_s\nabla\!\cdot\bm D
 +\bm M_s^{\rm chem}-\dot\omega_s\bm U_s .
\end{aligned}
\end{equation}
The term \(-\dot\omega_s\bm U_s\) comes from the species mass balance. Since consumed mass carries its own momentum in Eq.~\eqref{eq:air5_chem_momentum}, only production at a different velocity contributes directly to chemical acceleration,
\[
 \bm M_s^{\rm chem}-\dot\omega_s\bm U_s
 =\sum_r P_{sr}(\bm U_r^{\rm birth}-\bm U_s).
\]

Consider a smooth, nonreacting ideal mixture without differential body forces or thermal diffusion. Suppose relative momentum relaxes much faster than the driving forces vary. After the initial relaxation layer, the small drift varies on the flow scales~\cite{Huo2019HighFriction}. The acceleration difference
\[
 D_t^{(s)}\bm U_s-D_t\bm U
 =D_t\bm w_s+(\bm w_s\cdot\nabla)\bm U+(\bm w_s\cdot\nabla)\bm w_s
\]
is then \(O(\mathrm{Kn})\) even for nonzero diffusion fluxes. Steadiness alone does not eliminate the convective terms. On the same smooth scales, the divergences of \(\bm\sigma_s\) and \(\bm D\) are \(O(\mathrm{Kn})\) and \(O(\mathrm{Kn}^2)\), respectively. When these terms and relative inertia are small compared with the pressure driving force, Eq.~\eqref{eq:air5_SM_driving_force} reduces to
\[
 \nabla p_s-Y_s\nabla p\simeq\bm M_s^{\rm mech}.
\]
Substituting \(p_s=X_sp\) and Eq.~\eqref{eq:air5_drag} and dividing by \(p\) yields
\begin{equation}\label{eq:air5_SM_pressure}
 \nabla X_s+(X_s-Y_s)\nabla\ln p
 \simeq\sum_{r\ne s}\frac{X_sX_r}{D_{sr}}(\bm U_r-\bm U_s),\qquad
 \sum_s\rho_s\bm w_s=\bm0.
\end{equation}
The two terms on the left describe composition and pressure diffusion. The second relation follows from the definition of the mass-averaged velocity and closes the Stefan--Maxwell system, which determines only relative species velocities. Section~\ref{sec:verification} tests the isobaric limit. In reacting flow, this reduction also requires the net chemical contribution in Eq.~\eqref{eq:air5_SM_driving_force} to be negligible~\cite{BotheDreyer2015}. The solver retains the full species momentum equations~\eqref{eq:air5_macro}.

\section{Numerical method}

\subsection{Finite-volume mesh and reconstruction}

Cell \(i\) has volume \(V_i\) and outward face normals \(\bm n_f\) on faces of area \(A_f\). At interior faces we apply weighted least squares with discontinuity feedback (DFF)~\cite{Ji2021} to
\[
 \bm V^{\rm rec}
 =\bigl(\rho,\{\ln Y_s\},\{\bm U_s\},T_{\rm tr},T_{\rm ve}\bigr)^T .
\]
For mass fractions spanning many orders of magnitude, linear extrapolation in \(Y_s\) toward lower concentrations can undershoot zero. We therefore reconstruct \(\ln Y_s\) by default. Exponentiation preserves positivity but can amplify slope errors when extrapolating from trace to much higher concentrations. We check the normalized face values on each side,
\[
 Y_{s,f}^{\log}=\frac{\exp(\ell_s)}{\sum_r\exp(\ell_r)},\qquad
 \rho_{s,f}=\rho_f Y_{s,f}^{\log}.
\]
Here \(\ell_s\) denotes the face trace of \(\ln Y_s\). A zero in the stencil suppresses that species' log slope. Species absent from the cell remain absent and are omitted from the normalization.

If any \(Y_{s,f}^{\log}\) exceeds twice the stencil maximum \(Y_{s,\max}\) and \(Y_{s,f}^{\log}-Y_{s,\max}>10^{-12}\), we switch the entire composition on that face side to linear reconstruction in \(Y_s\). We use the same stencil, including cell \(i\), and a common slope factor to ensure nonnegativity before normalization.

We convert the traces and limited gradients to conservative form by Eq.~\eqref{eq:air5_energies} and the chain rule. Density, energy and drift checks can reduce the reconstruction to first order, suppressing the corresponding slopes. At walls a one-sided least-squares fit to real cells gives the gas trace and its limited gradients.

\subsection{Interior fluxes and local exchange terms}
\label{sec:air5_face_flux}

Multi-temperature GKS constructs the interface distribution with internal-energy exchange frozen and includes its moment in the cell balance~\cite{Xu2006-2T,Xu2008-2T,Cao2018-2T}. Here the local species velocities and both temperatures enter the reconstructed distributions. Interspecies momentum exchange, chemical reactions and VT relaxation are frozen during the interface evolution. With \(u_n=\bm u\cdot\bm n_f\), the transport equation and its species flux moment are
\begin{equation}\label{eq:air5_face_transport}
 \frac{\partial f_s}{\partial t}+\bm u\cdot\frac{\partial f_s}{\partial\bm x}
 =\frac{g_s-f_s}{\tau},\qquad
 \bm F^{\rm kin}_{s,n}(t)=\int u_n\bm\psi_s f_{s,f}\,\ud\Xi_s .
\end{equation}
Here \(f_{s,f}\) is the face distribution, \(\bm\psi_s\) contains its mass, momentum and energy weights, and \(\ud\Xi_s\) denotes integration over molecular and internal velocities. The complementary local equation, as in the transport and exchange formulation of reactive UGKS~\cite[Eqs.~(14) and (15)]{Wei2024UGKS}, is
\begin{equation}\label{eq:air5_local_exchange}
 \left.\frac{\partial f_s}{\partial t}\right|_{\rm exchange}
 =Q_s^{\rm mech}+Q_s^{\rm chem}+Q_s^{\rm VT}.
\end{equation}
Its moments in Eq.~\eqref{eq:air5_source_moments} give the source rates per unit volume. Combining them with the outward numerical fluxes yields the semi-discrete balance for the 22 cell variables,
\begin{equation}\label{eq:air5_residual}
 V_i\frac{\ud\bm W_i}{\ud t}
 =-\sum_{f\subset\partial\Omega_i} A_f\bm F_{i,f}
 +V_i\bigl(\bm S_i^{\rm mech}+\bm S_i^{\rm chem}+\bm S_i^{\rm VT}\bigr)
 \equiv\bm R_i .
\end{equation}
The flux \(\bm F_{i,f}\) includes the energy correction specified below. The steady implicit iteration uses this combined residual (Sec.~\ref{sec:air5_implicit_advance}).

For the rotational and effective vibrational--electronic variables \(\bm\xi_r\) and \(\bm\xi_{\mathrm{ve},s}\), the integration measure and the moment vector are
\begin{equation}\label{eq:air5_psi}
\begin{aligned}
 \ud\Xi_s&=\ud\bm u\,\ud\bm\xi_r\,\ud\bm\xi_{\mathrm{ve},s},\\
 \bm\psi_s&=\left(1,\ \bm u,\
 \frac{|\bm u|^2+|\bm\xi_r|^2+|\bm\xi_{\mathrm{ve},s}|^2}{2},\
 \frac{|\bm\xi_{\mathrm{ve},s}|^2}{2}\right)^T .
\end{aligned}
\end{equation}
Each species contributes six auxiliary moments, comprising one density, three momenta and two energies. The fifth weight includes modal energy but excludes the chemical reference energy. For any set of five such vectors \(\bm b_s=(b_{\rho,s},\bm b_{m,s},b_{E,s},b_{{\rm ve},s})^T\), define
\begin{equation}\label{eq:air5_flux_assembly}
 \mathcal A(\{\bm b_s\}_s)=
 \begin{pmatrix}
 \{b_{\rho,s}\}_s\\
 \{\bm b_{m,s}\}_s\\
 \displaystyle\sum_s(b_{E,s}+e_{{\rm ref},s}b_{\rho,s})\\
 \displaystyle\sum_s b_{{\rm ve},s}
 \end{pmatrix}.
\end{equation}
Thus the moment operation in Eq.~\eqref{eq:air5_source_moments} is
\(\mathcal P f=\mathcal A(\{\int\bm\psi_s f_s\,\ud\Xi_s\}_s)\).
Of the 30 auxiliary moments, the cell update retains five densities, 15 momentum components and two energy sums. The same map assembles the 22 flux components.

For each reconstructed species we represent the spatial and temporal slopes of the local Maxwellian by \(\bm a_sg_s\) and \(A_sg_s\). Their coefficients follow from the spatial moment gradients and transport compatibility, respectively (\ref{sec:kinetic_moments}). The six compatibility conditions and the first-order CE trace are~\cite{Xu2001,Gao2025}
\begin{equation}\label{eq:air5_compatibility}
 \int \bm\psi_s(\bm a_s\cdot\bm u+A_s)g_s\,\ud\Xi_s=\bm0,\qquad
 f_s^{\rm CE}(\tau)=g_s[1-\tau (\bm a_s\cdot\bm u+A_s)] .
\end{equation}
The time slope \(A_s\) describes the auxiliary transport problem. It excludes the exchange terms in Eq.~\eqref{eq:air5_local_exchange}.

\paragraph{Interior face evolution}
Let \(\bm n_f\) point from \(L\) to \(R\), with \(H(u_n)=1\) for \(u_n>0\) and zero otherwise. We first combine the incoming moments of the reconstructed Maxwellians,
\begin{equation}\label{eq:air5_center}
 \widehat{\bm W}_{s,0}=
 \int_{u_n>0}\bm\psi_s g_{s,L}\,\ud\Xi_s+
 \int_{u_n<0}\bm\psi_s g_{s,R}\,\ud\Xi_s,\qquad
 \bm W_0=\mathcal A(\{\widehat{\bm W}_{s,0}\}_s).
\end{equation}
Write the six entries of \(\widehat{\bm W}_{s,0}\) as
\((\hat\rho_s,\hat{\bm m}_s,\widehat{\mathcal E}_s,\widehat{\mathcal E}_{{\rm ve},s})^T\).
We retain \(\rho_{s,0}=\hat\rho_s\) and \(\rho_{s,0}\bm U_{s,0}=\hat{\bm m}_s\). The two energy sums determine a single pair of interface temperatures through
\[
 \sum_s\hat\rho_s e_{{\rm ve},s}(T_{{\rm ve},0})
 =\sum_s\widehat{\mathcal E}_{{\rm ve},s},\qquad
 T_{{\rm tr},0}=
 \frac{\sum_s\bigl(\widehat{\mathcal E}_s-\widehat{\mathcal E}_{{\rm ve},s}
             -\tfrac12\hat\rho_s|\bm U_{s,0}|^2\bigr)}
      {\sum_s\hat\rho_s c_{v,{\rm tr},s}} .
\]
The reference energies cancel because the species densities are unchanged. We rebuild each \(g_{s,0}\) from Eq.~\eqref{eq:air5_maxwellian} at these temperatures. This preserves both energy sums while allowing individual energy moments to change. We apply the same mapping to the incoming moment gradients by the chain rule.

\paragraph{Interface evolution interval}
For steady calculations, we distinguish the interval \(\Delta t_f\) used to evolve the interface distribution from the pseudo-time step used to update the cell averages (Sec.~\ref{sec:air5_implicit_advance}). In cell \(i\), we set \(h_i=V_i/\max_{f\subset\partial\Omega_i}A_f\) and estimate a time scale from advection, acoustic propagation and diffusion,
\[
 \frac{1}{\delta t_i}=
 \max_{s:\,\rho_{s,i}>0}\left[
 \frac{|\bm U_{s,i}|+c_{s,i}}{h_i}
 +\max\!\left(\frac43,\frac{\gamma_{\mathrm{tr},s}}{Pr_{\rm CFL}}\right)
 \frac{R_sT_{\mathrm{tr},i}\tau_i}{h_i^2}\right],
 \qquad
 c_{s,i}=\sqrt{\gamma_{\mathrm{tr},s}R_sT_{\mathrm{tr},i}} .
\]
Here \(\gamma_{\mathrm{tr},s}=1+R_s/c_{v,\mathrm{tr},s}\) and \(\tau_i=\mu_{\mathrm{mix},i}/p_i\). The estimate uses \(Pr_{\rm CFL}=0.7\) only for time-step selection. The heat-flux correction uses \(Pr_{\mathrm{tr},s}\) instead.
The same interval applies to all interior faces when evaluating the time-averaged flux,
\[
 \Delta t_{\min}=\min_i\delta t_i,\qquad
 \Delta t_f=C_f\Delta t_{\min},\qquad C_f=0.075 .
\]
The relaxation time in the exponential weights includes a pressure-jump term~\cite{Ji2021},
\begin{equation}\label{eq:air5_num_tau}
 \tau_{n,s}=\tau+C_{\rm p}\Delta t_f
 \frac{|p_{s,L}-p_{s,R}|}{p_{s,L}+p_{s,R}},\qquad C_{\rm p}=1 .
\end{equation}
Following Ji et al.~\cite[Eq.~(5)]{Ji2021}, we use \(\tau_{n,s}\) only in the exponential weights. The CE terms retain \(\tau\). For each species the second-order interface distribution is
\begin{equation}\label{eq:air5_face_evolution}
\begin{aligned}
 f_{s,f}(t)={}&(1-e^{-t/\tau_{n,s}})g_{s,0}\\
 &+\big[(t+\tau)e^{-t/\tau_{n,s}}-\tau \big](\bm a_{s,0}\cdot\bm u)g_{s,0}\\
 &+\big[t-\tau +\tau e^{-t/\tau_{n,s}}\big]A_{s,0}g_{s,0}\\
 &+e^{-t/\tau_{n,s}}g_{s,L}\big[1-(t+\tau)\bm a_{s,L}\cdot\bm u-\tau A_{s,L}\big]H(u_n)\\
 &+e^{-t/\tau_{n,s}}g_{s,R}\big[1-(t+\tau)\bm a_{s,R}\cdot\bm u-\tau A_{s,R}\big][1-H(u_n)].
\end{aligned}
\end{equation}
\paragraph{Steady interior flux}
Consider a smooth face at which the left, right and central states and slopes coincide. The exponential terms in Eq.~\eqref{eq:air5_face_evolution} cancel, leaving
\[
 f_{s,f}(t)=f_s^{\rm CE}(\tau)+tA_sg_s .
\]
By the momentum rows of Eq.~\eqref{eq:air5_compatibility}, the normal mass flux of \(f_s^{\rm CE}\) is \(\rho_s U_{s,n}\), where \(U_{s,n}=\bm U_s\cdot\bm n_f\). Time averaging the second term adds \(\Delta t_f G_s/2\), with
\begin{equation}\label{eq:air5_transport_prediction}
 G_s=\int u_n A_s g_s\,\ud\Xi_s
 =-\bm n_f\cdot\nabla\!\cdot
  (\rho_s\bm U_s\otimes\bm U_s+p_s\bm I).
\end{equation}
In a steady nonreacting flow with negligible stress divergence, the momentum balance gives
\[
 G_s+\bm n_f\cdot\bm M_s^{\rm mech}\simeq0 .
\]
Thus \(G_s\) can remain nonzero at steady state. The cell source balances the transport of species momentum, but its species mass moment is zero.

Starting from the time-averaged GKS flux~\cite{Xu2005,PanZhongZhuo2018Implicit}, we remove the explicit central prediction \(tA_{s,0}g_{s,0}\) at the distribution level. The resulting steady flux applies this correction to all six components,
\begin{equation}\label{eq:air5_corrected_flux}
 \bm F_{s,n}^{\rm corr}=
 \frac{1}{\Delta t_f}\int_0^{\Delta t_f}\bm F^{\rm kin}_{s,n}(t)\,\ud t
 -\frac{\Delta t_f}{2}\int u_n\bm\psi_s A_{s,0}g_{s,0}\,\ud\Xi_s
 +\Delta\bm F_{s,n}^{\rm heat}.
\end{equation}
The remaining central term \(-\tau(1-e^{-t/\tau_{n,s}})A_{s,0}g_{s,0}\) and the incoming CE terms together recover the physical CE trace for matching states and slopes. At a jump, the exponential relaxation of the incoming distributions persists even when the slopes vanish. The steady diffusion test in Sec.~\ref{sec:steady_binary} isolates the mass-flux contribution in Eq.~\eqref{eq:air5_transport_prediction}. The argument does not establish exact balance for general reacting flows or higher moments.

The flux for the cell on the left is \(\bm F_{L,f}=\mathcal A(\{\bm F_{s,n}^{\rm corr}\}_s)\) and the cell on the right receives its negative.

At an interior face, \(\bm H_{s,0}\) denotes the normal flux moment of \(f_{s,0}^{\rm CE}-g_{s,0}\) evaluated with the physical \(\tau\). We subtract modal transport and stress work to isolate the BGK translational--rotational heat flux. We add the difference between the target and BGK heat fluxes to the total-energy flux alone~\cite{Xu2001,Xu2005},
\begin{equation}\label{eq:air5_pr}
\begin{aligned}
 q_{{\rm tr},s,n}^{\rm BGK}
 &=H_{E_s,0}-H_{E_{\mathrm{ve},s},0}-\bm U_{s,0}\cdot\bm H_{\bm m_s,0},\\
 \Delta F_{E_s,n}^{\rm heat}
 &=\left(\frac{\kappa_{\mathrm{tr},s}}{\kappa_{\mathrm{tr},s}^{\rm BGK}}-1\right)q_{{\rm tr},s,n}^{\rm BGK}
  =(Pr_{\mathrm{tr},s}^{-1}-1)q_{{\rm tr},s,n}^{\rm BGK}.
\end{aligned}
\end{equation}
The corrected conductive contribution is \(q_{{\rm tr},s,n}^{\rm BGK}/Pr_{\mathrm{tr},s}\). The vibrational--electronic heat flux already has the target conductivity in Eq.~\eqref{eq:air5_constitutive_link}.
The instantaneous limit of Eq.~\eqref{eq:air5_corrected_flux} follows by evaluating Eq.~\eqref{eq:air5_face_evolution} at \(t=0\). The central terms vanish, leaving the two incoming CE distributions and the heat-flux correction,
\begin{equation}\label{eq:air5_stage0}
 \bm F_{s,n}^{0}=
 \int_{u_n>0}u_n\bm\psi_s f_{s,L}^{\rm CE}(\tau)\,\ud\Xi_s
 +\int_{u_n<0}u_n\bm\psi_s f_{s,R}^{\rm CE}(\tau)\,\ud\Xi_s
 +\Delta\bm F_{s,n}^{\rm heat}(\tau).
\end{equation}
Both half-space integrals use the CE traces from Eq.~\eqref{eq:air5_compatibility}. When the CE and heat corrections vanish, Eq.~\eqref{eq:air5_stage0} reduces to classical kinetic flux vector splitting (KFVS) of the two Maxwellians.
\subsection{Kinetic wall boundary condition for reacting flows}

We combine a species mass balance with Maxwell diffuse reflection and full thermal accommodation in both energy modes~\cite{Maxwell1879,Zhang2025,GaoGKBCSubmitted}. The emitted molecules equilibrate with the wall, while the gas can exhibit velocity slip and a temperature jump~\cite{Struchtrup2013Maxwell}. In the wall frame the normal points into the gas. The incident distribution at \(t=0\) retains the CE time slope but contains no explicit \(tA_{s,g}g_{s,g}\) term,
\begin{equation}\label{eq:air5_wall_incoming_f}
 f_s^{\rm in,0}(\bm u,\bm\xi_r,\bm\xi_{\mathrm{ve},s})
 =g_{s,g}\left[1-\theta_{s,w}\tau_{\mathrm{CE},s,w}
                    (\bm a_{s,g}\cdot\bm u+A_{s,g})\right],\qquad u_n<0.
\end{equation}
The subscript \(g\) denotes the one-sided gas trace. We use the same bounded relaxation time for the incident CE term and the wall Prandtl correction,
\begin{equation}\label{eq:air5_wall_cap}
 \tau_{q,s,w}=\tau_{\mathrm{CE},s,w}
 =\min\!\left(\frac{\mu_{\rm mix,g}}{p_g},\,2000\,\Delta t_{\min}\right).
\end{equation}
Long et al.~\cite{Long2026GKBC} apply the factor 2000 to the adjacent cell's local step. We use the global minimum \(\Delta t_{\min}\) from Sec.~\ref{sec:air5_face_flux} before multiplication by either CFL number. This cap leaves the physical BGK relaxation time unchanged. When needed for a nonnegative incident mass rate, \(0\leq\theta_{s,w}\leq1\) scales all incident CE moments of species \(s\) together. The incident mass rate per unit area and the emitted density satisfy
\begin{equation}\label{eq:air5_wall_incident}
 J_s^{\rm in}=-\int_{u_n<0}u_n f_s^{\rm in,0}\,\ud\Xi_s,\qquad
 \rho_{s,w}=\frac{J_s^{\rm out}}{\sqrt{R_sT_w/(2\pi)}} .
\end{equation}
The conversion fractions \(\gamma_s\) determine the outgoing mass rates,
\begin{equation}\label{eq:air5_wall_map}
\begin{aligned}
 J_{\mathrm{N_2}}^{\rm out}&=J_{\mathrm{N_2}}^{\rm in}+\gamma_{\mathrm N}J_{\mathrm N}^{\rm in}
        +\frac{M_{\mathrm N}}{M_{\mathrm{NO}}}\gamma_{\mathrm{NO}}J_{\mathrm{NO}}^{\rm in},\\
 J_{\mathrm{O_2}}^{\rm out}&=J_{\mathrm{O_2}}^{\rm in}+\gamma_{\mathrm O}J_{\mathrm O}^{\rm in}
        +\frac{M_{\mathrm O}}{M_{\mathrm{NO}}}\gamma_{\mathrm{NO}}J_{\mathrm{NO}}^{\rm in},\\
 J_s^{\rm out}&=(1-\gamma_s)J_s^{\rm in},\qquad s=\mathrm{N,O,NO}.
\end{aligned}
\end{equation}
We consider only the non-catalytic and fully catalytic limits, with
\((\gamma_{\mathrm N},\gamma_{\mathrm O},\gamma_{\mathrm{NO}})=(0,0,0)\) and \((1,1,1)\), respectively. In the latter case the wall returns the nitrogen and oxygen in incident NO as \(\mathrm{N_2}\) and \(\mathrm{O_2}\). The mapping conserves each element and specifies mass rates without prescribing gas-side mass fractions.

The emitted Maxwellian \(g_{s,w}\) in Eq.~\eqref{eq:air5_maxwellian} has density \(\rho_{s,w}\) from Eq.~\eqref{eq:air5_wall_incident}, zero mean velocity in the wall frame and both temperatures equal to \(T_w\). Combining the two half spaces gives the wall distribution and its 22-component flux,
\begin{equation}\label{eq:air5_wall_flux}
\begin{aligned}
 f_{s,w}^0 &=
 \begin{cases}
 f_s^{\rm in,0}, & u_n<0,\\
 g_{s,w}, & u_n>0,
 \end{cases}\\
 \bm F_w^0&=\mathcal A\!\left(\left\{
 \int u_n\bm\psi_s f_{s,w}^0\,\ud\Xi_s+\Delta\bm F_{s,w}^{\rm heat}
 \right\}_s\right).
\end{aligned}
\end{equation}
For the wall Prandtl correction we use Eq.~\eqref{eq:air5_pr} with the incident half-space moment of \(f_s^{\rm in,0}-g_{s,g}\) and the gas-trace velocity \(\bm U_{s,g}\). The correction affects only total energy. The mass rows give
\[
 F_{\rho_s,w}^0=J_s^{\rm out}-J_s^{\rm in},\qquad
 \sum_s F_{\rho_s,w}^0=0 .
\]
The outward cell residual uses \(-\bm F_w^0\). For a stationary, non-ablating wall, we report the normal load per unit area and the net energy flux into the solid, including the Prandtl correction, as
\begin{equation}\label{eq:air5_heat}
 p_w=\sum_sF_{\rho_s U_{s,n},w}^0,\qquad
 q_w=-F_{\rho E,w}^0 .
\end{equation}
Surface traction does no work on a stationary wall, even with gas slip. To decompose \(q_w\), we evaluate \(h_s\) and \(e_{\mathrm{ve},s}\) at the temperatures of the wall-adjacent gas cell and define
\begin{equation}\label{eq:air5_heat_split}
\begin{aligned}
 q_{h,w}&=-\sum_s h_s F_{\rho_s,w}^0,\\
 q_{\mathrm{ve},w}&=-F_{\rho E_{\mathrm{ve}},w}^0+\sum_s e_{\mathrm{ve},s}F_{\rho_s,w}^0,\\
 q_{\mathrm{tr},w}^{\mathrm{rem}}&=q_w-q_{h,w}-q_{\mathrm{ve},w}.
\end{aligned}
\end{equation}
The second line subtracts the vibrational--electronic energy carried by species mass transfer from the net modal flux into the wall, \(-F_{\rho E_{\mathrm{ve}},w}^0\), since \(q_{h,w}\) already includes it. The remainder \(q_{\mathrm{tr},w}^{\mathrm{rem}}\) includes translational--rotational conduction and residual mechanical energy transport. The chemical reference energy in \(h_s\) accounts for surface recombination (Eq.~\eqref{eq:air5_energies}).

\subsection{Implicit pseudo-time advancement}
\label{sec:air5_implicit_advance}

We use multicolor implicit sweeps to drive the full residual in Eq.~\eqref{eq:air5_residual} to zero. The Jacobian approximations enter only the increment equation.

Let \(\delta\bm W=\bm W^{k+1}-\bm W^k\) and denote the pseudo-time step in cell \(i\) by \(\Delta t_{p,i}\). Define the summed outward flux and total local source by
\[
 \bm G_i=\sum_f A_f\bm F_{i,f},\qquad
 \bm S_i=\bm S_i^{\rm mech}+\bm S_i^{\rm chem}+\bm S_i^{\rm VT}.
\]
Equation~\eqref{eq:air5_residual} gives the backward-Euler increment equation
\begin{equation}\label{eq:air5_implicit}
\begin{aligned}
 &\frac{V_i}{\Delta t_{p,i}}\delta\bm W_i
 +\bigl[\bm G_i(\bm W^k+\delta\bm W)-\bm G_i(\bm W^k)\bigr]\\
 &\qquad=\bm R_i(\bm W^k)
 +V_i\bigl[\bm S_i(\bm W_i^k+\delta\bm W_i)-\bm S_i(\bm W_i^k)\bigr].
\end{aligned}
\end{equation}
The old residual already contains the source at \(\bm W_i^k\), so Eq.~\eqref{eq:air5_implicit} adds only its change. Let \(\widetilde J_{F,ij}\) approximate the flux Jacobian block \(\partial\bm G_i/\partial\bm W_j\), and let \(\mathcal N(i)\) denote the face neighbors of cell \(i\). With approximate mechanical and VT source Jacobians \(\widetilde J_i^{\rm mech}\) and \(\widetilde J_i^{\rm VT}\), the coupled update retains the full chemistry source difference,
\begin{equation}\label{eq:air5_implicit_coupled}
\begin{aligned}
 &\left[\frac{V_i}{\Delta t_{p,i}}I+\widetilde J_{F,ii}
       -V_i(\widetilde J_i^{\rm mech}+\widetilde J_i^{\rm VT})\right]\delta\bm W_i
 +\sum_{j\in\mathcal N(i)}\widetilde J_{F,ij}\delta\bm W_j\\
 &\qquad=\bm R_i(\bm W^k)
 +V_i\bigl[\bm S^{\rm chem}(\bm W_i^k+\delta\bm W_i)-\bm S^{\rm chem}(\bm W_i^k)\bigr].
\end{aligned}
\end{equation}

\paragraph{Local and neighbor flux Jacobians}
The local flux block follows the Lax--Friedrichs-type splitting of the Euler flux Jacobian used by Xu et al.~\cite{Xu2005}. With the dissipation coefficient \(\alpha_f\) held fixed, the centered Euler contributions evaluated at the same cell average cancel in the face sum because \(\sum_f A_f\bm n_f=\bm 0\). The local block and its sum with the pseudo-time term are
\begin{equation}\label{eq:air5_local_flux_block}
 \widetilde J_{F,ii}=\left(\frac12\sum_{f\subset\partial\Omega_i}A_f\alpha_f\right)I,
 \qquad D_{F,i}I=\frac{V_i}{\Delta t_{p,i}}I+\widetilde J_{F,ii} .
\end{equation}
For an interior face, the dissipation coefficient in Eq.~\eqref{eq:air5_local_flux_block} combines the largest normal wave speed with a viscous contribution,
\[
 \alpha_f=\max_{\substack{s\in S_{\rm sp}\\ k\in\{L,R\}}}
 \left(|\bm U_{s,k}\cdot\bm n_f|+
 c_{s,k}\right)
 +\frac{10\mu_f}{\rho_{\min,f}\ell_f} .
\]
We use the two cell averages, the larger mixture viscosity \(\mu_f\), the smaller density \(\rho_{\min,f}\) and \(\ell_f=(V_L+V_R)/(2A_f)\). At a physical boundary we use the adjacent cell \(i\) alone and set \(\ell_f=V_i/A_f\).
The pseudo-time step controls the increment in Eq.~\eqref{eq:air5_implicit}. Global stepping uses the minimum cell time scale from Sec.~\ref{sec:air5_face_flux}. Local stepping reuses the face spectral radii in Eq.~\eqref{eq:air5_local_flux_block}. The nominal steps are
\[
 \Delta t_{p,i}=
 \begin{cases}
 C_{\rm imp}\,\Delta t_{\min}, & \text{global (HEG and ELECTRE)},\\[4pt]
 \displaystyle C_{\rm imp}\,\frac{V_i}{\sum_{f\subset\partial\Omega_i} A_f\alpha_f},
 & \text{local (Apollo)} .
 \end{cases}
\]
We cap \(C_{\rm imp}\) at 8 for HEG and ELECTRE and set it to 1 for Apollo. At a fixed flow state, changing \(C_{\rm imp}\) leaves \(\Delta t_f\) and the wall relaxation-time cap unchanged.

We approximate the neighbor response using equilibrium KFVS half-fluxes~\cite{TanLi2017Implicit,ZhangJiXuImplicit}. Equation~\eqref{eq:air5_flux_assembly} assembles the species moments into a 22-component flux before differentiation,
\begin{equation}\label{eq:air5_kfvs_neighbor}
 \bm H_f^\pm(\bm W)=\mathcal A\!\left(\left\{
 \int_{\{\pm u_n>0\}}u_n\bm\psi_s g_s(\bm W)\,\ud\Xi_s
 \right\}_s\right),
 \qquad B_f^\pm(\bm W)=\frac{\partial\bm H_f^\pm}{\partial\bm W}.
\end{equation}
For the KFVS face flux \(\bm H_f^+(\bm W_L)+\bm H_f^-(\bm W_R)\), the outward-flux convention gives the neighbor blocks
\[
 \widetilde J_{F,LR}=A_f B_f^-(\bm W_R^k),\qquad
 \widetilde J_{F,RL}=-A_f B_f^+(\bm W_L^k).
\]
The derivatives are evaluated at the old cell averages and include the dependence of the two temperatures on the conservative state. This approximation combines KFVS neighbor blocks with a scalar local flux diagonal. Only interior faces contribute neighbor blocks. A physical boundary contributes its flux to the residual and \(A_f\alpha_f/2\) to the local diagonal, with no ghost-cell increment.

\paragraph{Mechanical and VT source Jacobians}
With \(\bm m_s=\rho_s\bm U_s\), the mechanical source in Eq.~\eqref{eq:air5_drag} becomes
\[
 \bm M_s^{\rm mech}=\sum_{r\ne s}\beta_{sr}(\rho_s\bm m_r-\rho_r\bm m_s),
 \qquad \beta_{sr}=\frac{K_{sr}}{\rho_s\rho_r}.
\]
Holding \(\beta_{sr}\) fixed at \(\bm W_i^k\) gives the momentum row for species \(s\),
\begin{equation}\label{eq:air5_drag_jacobian}
 (\widetilde J_i^{\rm mech}\delta\bm W_i)_{\bm m_s}
 = \sum_{r\ne s}\beta_{sr}
 \bigl(\rho_s\delta\bm m_r-\rho_r\delta\bm m_s
       +\bm m_r\delta\rho_s-\bm m_s\delta\rho_r\bigr).
\end{equation}
Each pair contributes oppositely to the two momentum rows. After substituting the density increments, we reuse one \(5\times5\) LU factorization with partial pivoting for all three momentum directions.

For VT, we freeze the equilibrium target in Eq.~\eqref{eq:air5_vib_source} and approximate the loss rate as locally proportional to the stored modal energy. The resulting Jacobian action is
\begin{equation}\label{eq:air5_vib_loss_variation}
 (\widetilde J_i^{\rm VT}\delta\bm W_i)_{\rho E_{\mathrm{ve}}}
 =-\lambda_{\mathrm{ve},i}\delta(\rho E_{\mathrm{ve}})_i,
 \qquad
 \lambda_{\mathrm{ve},i}=
 \frac{\sum_{s\in S_{\mathrm{mol}}}\rho_s e_{\mathrm{ve},s}(T_{\mathrm{ve}})/\tau_{v,s}}
      {(\rho E_{\mathrm{ve}})_i}.
\end{equation}
We evaluate the ratio at \(\bm W_i^k\), setting it to zero unless both terms are positive. The modal-energy diagonal increases by \(V_i\lambda_{\mathrm{ve},i}\).

\paragraph{Multicolor sweeps and chemistry iteration}
Starting from zero increments, we visit the colors in forward and reverse order in LU--SGS-type sweeps~\cite{YoonJameson1988,Xu2005,PanZhongZhuo2018Implicit}. Cells of one color share no face and are updated in parallel. At each cell visit, the latest available neighbor increments enter the right-hand side of Eq.~\eqref{eq:air5_implicit_coupled}. For the coupled local solve, define
\[
\begin{aligned}
 M_i&=D_{F,i}I-V_i(\widetilde J_i^{\rm mech}+\widetilde J_i^{\rm VT}),\\
 \bm b_i&=\bm R_i(\bm W^k)-\sum_{j\in\mathcal N(i)}\widetilde J_{F,ij}\delta\bm W_j .
\end{aligned}
\]
We first solve for a predictor by omitting only the change in the chemical source,
\[
 M_i\delta\bm W_i^{(0)}=\bm b_i .
\]
The predictor retains the old chemical source in \(\bm b_i\) and the mechanical and VT responses in \(M_i\). With both fixed, each Picard iteration recomputes the chemistry at the candidate state, solves for a provisional increment and applies damping,
\begin{equation}\label{eq:air5_chem_defect}
\begin{aligned}
 M_i\widehat{\delta\bm W}_i^{(\ell+1)}
 &=\bm b_i+V_i\bigl[\bm S^{\rm chem}(\bm W_i^k+\delta\bm W_i^{(\ell)})-\bm S^{\rm chem}(\bm W_i^k)\bigr],\\
 \delta\bm W_i^{(\ell+1)}
 &=\delta\bm W_i^{(\ell)}+\omega_\ell
 \bigl(\widehat{\delta\bm W}_i^{(\ell+1)}-\delta\bm W_i^{(\ell)}\bigr).
\end{aligned}
\end{equation}
We take \(\omega_\ell=0.7\) unless a smaller value is needed to maintain an admissible state. If the local solve fails, we shorten the local pseudo-time step and repeat the solve. After the sweeps we recompute the complete residual.

\begin{table}[H]
\centering
\small
\caption{Physical closures and numerical methods.}
\label{tab:model_summary}
\begin{tabular}{@{}ll@{}}
\toprule
Component & Model or method\\
\midrule
Governing equations & Five-species, multi-fluid, two-temperature\\
Thermodynamics & Regularized Gupta~\cite{Gupta1990}\\
Gas-phase kinetics & Gupta Air5 with Park-type control temperatures~\cite{Gupta1990,Park1989}\\
Reverse rates & \(k_r^b(T_{\rm tr})=k_r^f(T_{\rm tr})/K_{c,r}(T_{\rm tr})\)\\
Modal relaxation & Landau--Teller, Millikan--White/Park~\cite{Millikan1963,Park1990Book}\\
Momentum exchange & Pairwise drag from binary diffusion~\cite{Scalabrin2007,SU2Air5CollisionData}\\
Viscosity and heat conduction & Blottner--Wilke and Eucken-type~\cite{Blottner1971,Wilke1950,Eucken1913,Mason1962}\\
Interior flux & R2T-GKS\\
Reconstruction & WLSQ with composition limiting and DFF~\cite{Ji2021}\\
Wall boundary condition & Two-temperature kinetic boundary with catalysis~\cite{Maxwell1879,Zhang2025}\\
Implicit advancement & Multicolor LU--SGS-type sweeps\\
Source-term treatment & Point-implicit treatment\\
\bottomrule
\end{tabular}
\end{table}
\FloatBarrier

\section{Results and discussion}
\label{sec:results}
We first test source integration, recovery of Stefan--Maxwell diffusion and the steady interface flux.

For all three steady flows we monitor the normalized residuals of the 22 equations and the relative \(L_2\) changes in wall pressure and heating. Both wall tolerances are \(0.1\%\) over 1000 iterations for the HEG and ELECTRE medium-grid analyses and \(0.01\%\) per iteration for 100 consecutive iterations for Apollo.

\subsection{Verification of source terms and diffusion fluxes}
\label{sec:verification}
\subsubsection{Homogeneous thermochemical relaxation}
We isolate the chemical and vibrational source terms in a closed, adiabatic Air5 reactor at a fixed density of \(0.01\)~kg/m$^3$. Initially \(T_{\mathrm{tr}}=9000\)~K, \(T_{\mathrm{ve}}=4000\)~K and the mass fractions of \(\mathrm{N_2}\), \(\mathrm{O_2}\), \(\mathrm{NO}\), \(\mathrm{N}\) and \(\mathrm{O}\) are \(0.73\), \(0.23\), \(0.02\), \(0.01\) and \(0.01\), respectively. We integrate the R2T-GKS source terms with fourth-order Runge--Kutta (RK4) at a step of 62.5~ns and compare the results with an independent Radau IIA integration~\cite{HairerWanner1999Radau} of the same thermochemical model.

\begin{figure}[!htbp]\centering
\includegraphics[width=\linewidth]{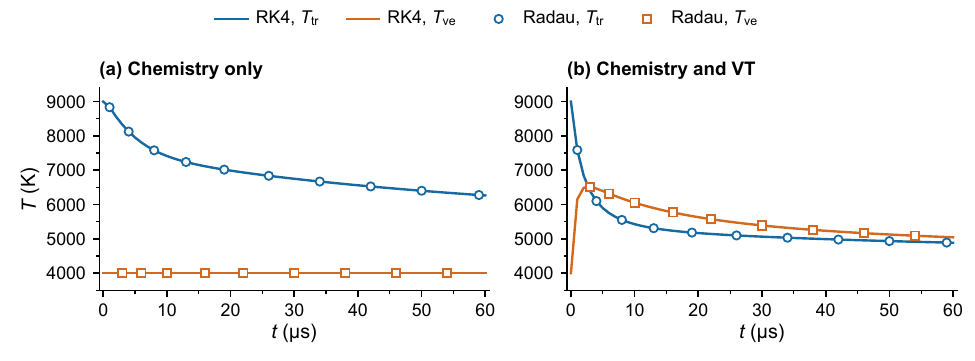}
\caption{Temperature histories in the closed Air5 reactor over the first \(60\,\mu\mathrm{s}\). Solid lines show the RK4 solution. Open circles and squares mark selected Radau IIA values of \(T_{\mathrm{tr}}\) and \(T_{\mathrm{ve}}\), respectively.}
\label{fig:reactor_temperature}
\end{figure}

With chemistry alone, \(T_{\mathrm{tr}}\) decreases while \(T_{\mathrm{ve}}\) remains at 4000~K (Fig.~\ref{fig:reactor_temperature}a). As the composition changes, Eq.~\eqref{eq:air5_vib_source} accounts for the change in vibrational--electronic energy at fixed \(T_{\mathrm{ve}}\). With VT relaxation, \(T_{\mathrm{ve}}\) rises to about 6516~K at \(3\,\mu\mathrm{s}\) and then decreases as the two temperatures approach one another (Fig.~\ref{fig:reactor_temperature}b).

Across both tests and 201 common output times over \(200\,\mu\mathrm{s}\), the maximum absolute differences are \(8.15\times10^{-4}\)~K for temperature and \(7.49\times10^{-8}\) for mass fraction. Total and elemental masses are conserved to roundoff, and total energy remains constant.

\clearpage
\subsubsection{Nonreacting diffusion in the Stefan--Maxwell limit}
We test the concentration-driven limit of Eq.~\eqref{eq:air5_SM_pressure} in a periodic Air5 mixture of length \(L=80\,\mu\mathrm{m}\). Initially all species are at rest at \(p_0=100\)~kPa and \(T_{\mathrm{tr}}=T_{\mathrm{ve}}=500\)~K. In the species order given above, the initial mole fractions are
\[
\begin{aligned}
 \bm X(x,0)&=\bm X_0+\bm a_1\cos(kx)+\bm a_2\cos(2kx),\qquad k=2\pi/L,\\
 \bm X_0&=(0.50,0.30,0.1998,0.0001,0.0001),\\
 \bm a_1&=(0.025,-0.010,-0.015,0,0),\qquad
 \bm a_2=(0,0.007,-0.007,0,0).
\end{aligned}
\]
Partial-pressure gradients accelerate the species against the drag in Eq.~\eqref{eq:air5_drag}. We disable chemistry and VT relaxation and use the instantaneous flux in Eq.~\eqref{eq:air5_stage0}, a global physical time step and a cell-local implicit drag update.

For scalar diffusion with constant diffusivity \(D\), the fundamental mode decays as \(\exp(-Dk^2t)\). Using the initial \(\mathrm{N_2}\)--\(\mathrm{O_2}\) binary diffusivity to set a reference scale for the mixture, we define
\[
 \tau_D=(D_{\mathrm{N_2,O_2}}k^2)^{-1}=2.63\,\mu\mathrm{s},
 \qquad t^*=t/\tau_D .
\]
The slowest linear relaxation time of relative momentum at the mean initial state is only 0.44~ns.

We use two Stefan--Maxwell (SM) comparisons. The local flux \(J_s^{\rm loc}\) follows from Eq.~\eqref{eq:air5_SM_pressure} using the R2T-GKS mole-fraction and pressure gradients, local composition and diffusivities. The independent solution \((X_s^{\rm ref},J_s^{\rm ref})\) evolves the isothermal, isobaric SM species balances in the molar-average frame with the same binary diffusivities. We use Fourier pseudospectral differentiation on 128 equally spaced points and DOP853 time integration. After averaging the reference species densities and momenta over each finite-volume cell, we evaluate \(J_s=\rho_s(U_{s,x}-U_x)\) relative to the mass-averaged velocity.

Let \(\bm X\) and \(\bm J\) denote the R2T-GKS profiles. The norms below combine all cells and the three major species \(\mathrm{N_2}\), \(\mathrm{O_2}\) and \(\mathrm{NO}\). With \(\bm X_0\) the initial spatial mean, we define
\begin{equation}\label{eq:sm_profile_errors}
 \varepsilon_X=\frac{\|\bm X(t)-\bm X^{\rm ref}(t)\|_2}
 {\|\bm X(0)-\bm X_0\|_2},\qquad
 \varepsilon_J^{a}=\frac{\|\bm J(t)-\bm J^{a}(t)\|_2}
 {\|\bm J^{a}(t)\|_2},\quad a\in\{\mathrm{loc},\mathrm{ref}\}.
\end{equation}

\begin{figure}[H]\centering
\includegraphics[width=\linewidth]{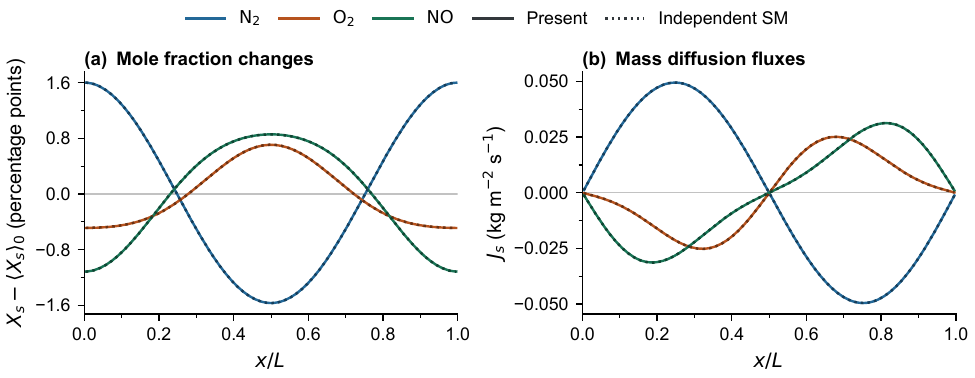}
\caption{Nonreacting Air5 diffusion on 128 cells at \(t^*=0.5\). (a) Mole-fraction departures from the initial spatial means in percentage points. (b) Mass diffusion fluxes relative to the mixture velocity, positive toward increasing \(x\). Solid lines give R2T-GKS and dotted lines give the independently evolved Stefan--Maxwell reference. The trace species are included in both calculations.}
\label{fig:verify_sm_diffusion}
\end{figure}

SM predicts an immediate flux wherever the initial composition gradient is nonzero. The initially stationary species develop this flux through momentum exchange and pressure forcing. On 128 cells, \(\varepsilon_J^{\rm loc}\) falls to \(0.37\%\) by 2.63~ns, while \(99.9\%\) of the initial perturbation norm remains. We compare profiles at \(t^*=0.5\) (\(t=1.31\,\mu\mathrm{s}\)), well after this adjustment but while concentration gradients remain appreciable. At this time the 128-cell solution retains \(60.7\%\) of the initial perturbation norm. Both profiles closely follow the independent SM solution (Fig.~\ref{fig:verify_sm_diffusion}).

\clearpage

Only the independent reference imposes constant pressure and temperature. At the comparison time, the largest deviations from the initial \(p\) and \(T_{\mathrm{tr}}\) over the 128 cells are 4.7~Pa and 0.0067~K. In Eq.~\eqref{eq:air5_SM_pressure} the \(L_2\) norm of \((X_s-Y_s)\partial_x\ln p\) is only \(0.00765\%\) of that of \(\partial_x X_s\). All three differences decrease with mesh refinement (Table~\ref{tab:verify_sm_diffusion}). Halving the time step on 64 cells changes \(\varepsilon_J^{\rm ref}\) from \(1.161\%\) to \(1.160\%\). These results support recovery of concentration-driven SM diffusion under fast mechanical relaxation. They do not independently validate pressure diffusion.

\begin{table}[H]\centering
\small
\caption{Relative \(L_2\) differences defined in Eq.~\eqref{eq:sm_profile_errors} at \(t^*=0.5\). The independent SM solution supplies the reference mole fractions.}
\label{tab:verify_sm_diffusion}
\begin{tabular}{@{}rrrr@{}}
\toprule
Cells & Mole fractions \(\varepsilon_X\) & Local SM flux \(\varepsilon_J^{\rm loc}\) & Independent SM flux \(\varepsilon_J^{\rm ref}\) \\
\midrule
32 & $2.811\%$ & $0.379\%$ & $7.239\%$ \\
64 & $0.442\%$ & $0.124\%$ & $1.161\%$ \\
128 & $0.066\%$ & $0.047\%$ & $0.163\%$ \\
\bottomrule
\end{tabular}
\end{table}
\FloatBarrier

\clearpage
\subsubsection{Steady binary diffusion with interspecies drag}
\label{sec:steady_binary}
\begingroup
\setlength{\abovedisplayskip}{6pt}
\setlength{\belowdisplayskip}{6pt}
\setlength{\intextsep}{7pt}
In this dimensionless 1D isothermal test, two species of equal molecular mass have opposite density and momentum perturbations about \(\rho_{s,0}=1/2\), \(U_{s,0}=0\). Thus \(\rho_1+\rho_2=1\) and \(m_1=-m_2\), where \(m_s=\rho_s U_s\). The mixture is at rest, so \(m_1\) is the diffusion flux of species 1.

Let \(u\) denote molecular velocity and \(M_0(u)=(2\pi)^{-1/2}\exp(-u^2/2)\) the unit-variance Maxwellian with zero mean. Writing \(f_1=M_0/2+\delta f_1\) gives
\[
 \delta\rho_1=\int\delta f_1\,\ud u,\qquad m_1=\int u\,\delta f_1\,\ud u .
\]
To first order \(m_1=U_1/2\), so \(g_1=\rho_1 M_0(u-U_1)\) gives \(\delta g_1=(\delta\rho_1+u m_1)M_0\). We take \(K_{12}=\beta(x)\rho_1\rho_2\) in Eq.~\eqref{eq:air5_drag}, so that
\[
 K_{12}(U_2-U_1)=\beta(x)(\rho_1m_2-\rho_2m_1)=-\beta(x)m_1 .
\]
For this test we choose a source \((b_0+b_1u)M_0\). Its mass and momentum moments are \(b_0\) and \(b_1\). Setting \(b_0=0\) and \(b_1=-\beta(x)m_1\) yields the linearized equation
\begin{equation}\label{eq:steady_binary_model}
 \partial_t\delta f_1+u\partial_x\delta f_1
 =\frac{\delta g_1-\delta f_1}{\tau}-\beta(x)m_1 uM_0 .
\end{equation}
We impose \(\delta\rho_1(x+1)=\delta\rho_1(x)-d\), periodic \(m_1\) and \(\int_0^1\delta\rho_1\,\ud x=0\). Steady mass conservation gives constant \(m_1=J_1\). For \(\delta f_1=\delta g_1\), transport balances drag at every \(u\) if
\begin{equation}\label{eq:steady_binary_exact}
 \frac{\ud\delta\rho_1}{\ud x}=-\beta(x)J_1,\qquad
 J_1=\frac{d}{\int_0^1\beta(x)\,\ud x}.
\end{equation}
For constant \(\beta\), \(\delta\rho_1=d(1/2-x)\). Despite this steady balance, the source-free predictor in Eq.~\eqref{eq:air5_transport_prediction} gives \((\partial_t m_1)_{\rm pred}=-\partial_x\delta\rho_1=\beta J_1\). The CE term vanishes because \((\partial_t\delta g_1)_{\rm pred}+u\partial_x\delta g_1=0\). Equation~\eqref{eq:air5_corrected_flux} removes the mean of the explicit central flux increment \(t\beta J_1\),
\begin{equation}\label{eq:steady_binary_offset}
 \overline F_{\rho,1}^{\rm uncorr}=J_1(1+\beta\Delta t_f/2),\qquad
 \overline F_{\rho,1}^{\rm corr}=F_{\rho,1}^{0}=J_1 .
\end{equation}
We solve the linear finite-volume system directly with centered linear reconstruction on \(N\) uniform cells, \(\tau=1/64\), \(d=0.04\) and \(\Delta t_f=0.075/N\). Both profiles give \(J_1=6.25\times10^{-4}\). On 32 cells with constant drag, the original flux is \(6.71875\times10^{-4}\), or \(7.5\%\) too high. This uniform bias cancels in the mass residual. For variable drag the correction reduces the error from \(8.876\%\) to \(0.136\%\) on the same mesh (Table~\ref{tab:steady_binary}).

\begin{table}[H]\centering
\small
\caption{Relative error (\%) of the face-averaged steady mass flux for the original and corrected time averages (Eq.~\eqref{eq:air5_corrected_flux}) and the instantaneous flux (Eq.~\eqref{eq:air5_stage0}). RO denotes roundoff (\(<10^{-11}\%\)).}
\label{tab:steady_binary}
\begin{tabular*}{\linewidth}{@{\extracolsep{\fill}}rrrrrrr@{}}
\toprule
 & \multicolumn{3}{c}{\(\beta=64\)} & \multicolumn{3}{c}{\(\beta=64[1+0.6\cos(2\pi x)]\)}\\
\cmidrule(lr){2-4}\cmidrule(l){5-7}
Cells & Original & Corrected & Instantaneous & Original & Corrected & Instantaneous\\
\midrule
16 & 15 & RO & RO & 18.08 & 1.0091 & 1.0072 \\
32 & 7.5 & RO & RO & 8.8762 & 0.13648 & 0.13641 \\
64 & 3.75 & RO & RO & 4.4199 & 0.017289 & 0.017286 \\
128 & 1.875 & RO & RO & 2.2096 & 0.0021647 & 0.0021647 \\
256 & 0.9375 & RO & RO & 1.1053 & 0.00027055 & 0.00027055 \\
\bottomrule
\end{tabular*}
\end{table}
\endgroup
\clearpage

\subsection{HEG shot 627 cylinder}
\subsubsection{Case setup and computational mesh}
Table~\ref{tab:flow_conditions} summarizes the freestream and wall conditions for the three hypersonic cases. All three use the five-species, two-temperature model and kinetic wall boundary condition in Table~\ref{tab:model_summary}.

\begin{table}[!htbp]\centering
\small
\caption{Freestream and isothermal wall conditions for the three hypersonic cases. The inlet mass fractions are normalized to unit sum. The Apollo values of \(10^{-16}\) keep the trace species positive in the numerical input.}
\label{tab:flow_conditions}\smallskip
\begin{tabular*}{\linewidth}{@{\extracolsep{\fill}}lccc@{}}
\toprule
Quantity & HEG 627 & ELECTRE (293 s) & Apollo AS-202 (4800 s)\\
\midrule
\(U_\infty\) (m/s) & 4776 & 4230 & 6210\\
\(\rho_\infty\) (kg/m\(^{3}\)) & \(3.208\times10^{-3}\) & \(6.944\times10^{-4}\) & \(1.37\times10^{-4}\)\\
\(p_\infty\) (Pa) & 687 & 53.05 & 8.294\\
\(T_{\mathrm{tr},\infty}=T_{\mathrm{ve},\infty}\) (K) & 694 & 265 & 210\\
\midrule
\(Y_{\mathrm{N_2},\infty}\) & 0.73555 & 0.77 & 0.77\\
\(Y_{\mathrm{O_2},\infty}\) & 0.1340 & 0.23 & 0.23\\
\(Y_{\mathrm{NO},\infty}\) & 0.0509 & 0 & \(10^{-16}\)\\
\(Y_{\mathrm{N},\infty}\) & \(10^{-9}\) & 0 & \(10^{-16}\)\\
\(Y_{\mathrm{O},\infty}\) & 0.07955 & 0 & \(10^{-16}\)\\
\midrule
\(T_w\) (K) & 300 & 343 & 1100\\
Wall catalysis & None and full & Full & Full\\
\bottomrule
\end{tabular*}
\end{table}

We use the HEG 627 cylinder experiment of Karl, Martinez Schramm and Hannemann~\cite{Karl2003} to examine the effect of wall catalysis on heating. We compare wall pressure, heat flux, shock stand-off distance and stagnation-line profiles on the same \(128\times160\) mesh. Only the catalytic redistribution of incident mass changes between the two calculations.

The cylinder radius is \(R=45\) mm. We extrude a half-cylinder mesh by one cell in the spanwise direction and impose symmetry on the half-plane and spanwise boundaries. Mesh dimensions are given in radial-by-angular order.

For all three hypersonic cases, we define the grid Reynolds number as \(\mathrm{Re}_{\Delta n}=\rho_\infty U_\infty\Delta n_1/\mu_\infty\), using the full height \(\Delta n_1\) of the first wall-normal cell and the freestream mixture viscosity \(\mu_\infty\). On the \(128\times160\) HEG mesh, \(\Delta n_1=10.4\,\mu\mathrm{m}\) gives \(\mathrm{Re}_{\Delta n}\simeq4.83\).

\begin{figure}[!htbp]\centering
\includegraphics[width=\linewidth]{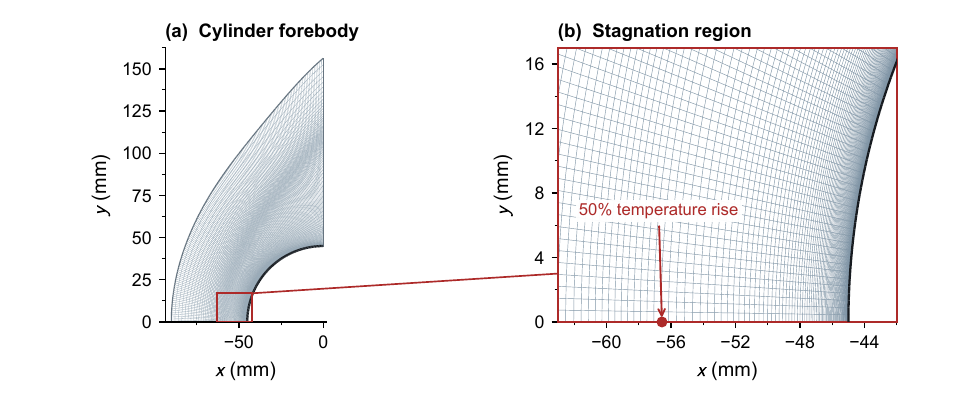}
\caption{Medium HEG 627 cylinder mesh, with $128\times160$ cells in the cross-section and one cell along the span. (a) Computed forebody section. (b) Enlargement of the region outlined in red. The dot marks the 50\% rise in \(T_{\mathrm{tr}}\) on the stagnation line for the fully catalytic wall. The black curve is the cylinder wall.}
\label{fig:heg_grid_geometry}
\end{figure}

Figure~\ref{fig:heg_grid_geometry} illustrates the $128\times160$ medium mesh in the cylinder cross-section. The enlargement spans the bow shock and the near-wall layers on the stagnation line.

\subsubsection{Wall heat-flux sensitivity to mesh resolution}
\label{sec:heg_grid_sensitivity}
\begin{figure}[htbp]\centering
\includegraphics[width=\linewidth]{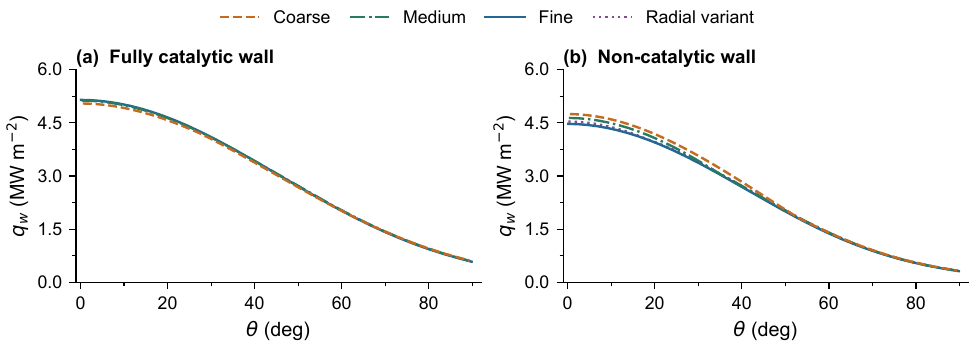}
\caption{HEG 627 wall heat-flux sensitivity to mesh resolution. (a) Fully catalytic wall. (b) Non-catalytic wall. The radial variant in (b) has $192\times320$ cells.}
\label{fig:heg_grid_sensitivity}
\end{figure}

Figure~\ref{fig:heg_grid_sensitivity} compares wall heat fluxes on the \(64\times80\), \(128\times160\) and \(256\times320\) meshes. The relative \(L_2\) difference between the medium and fine profiles is \(0.39\%\) for the fully catalytic wall and \(2.91\%\) for the non-catalytic wall (Table~\ref{tab:heg_heat_grid}). Both mesh directions change in this comparison. To isolate the effect of radial refinement for the non-catalytic wall, we include a \(192\times320\) mesh only in this grid study. With 320 angular cells fixed, increasing the radial count from 192 to 256 changes the profile by \(0.94\%\) in the relative \(L_2\) norm and the heat flux at \(\theta=1^\circ\) by \(1.50\%\).

\begin{table}[htbp]\centering\small
\caption{Relative differences in HEG 627 wall heat flux over the angular range shared by each grid pair. The whole-profile difference is the $L_2$ norm of the difference divided by the norm of the reference profile. The local columns give absolute relative differences at individual angles. The $192\times320$ row is a separate radial-grid comparison.}
\label{tab:heg_heat_grid}\smallskip
\begin{tabular}{@{}lllrrr@{}}
\toprule
Wall & Grid & Reference grid & Whole profile ($L_2$) & At $\theta=1^\circ$ & Largest local difference \\
\midrule
Fully catalytic & $64\times80$ & $128\times160$ & 1.35\% & 1.64\% & 1.64\% \\
 & $128\times160$ & $256\times320$ & 0.39\% & 0.34\% & 1.73\% \\
\addlinespace
Non-catalytic & $64\times80$ & $128\times160$ & 2.98\% & 2.33\% & 5.38\% \\
 & $128\times160$ & $256\times320$ & 2.91\% & 3.76\% & 3.77\% \\
 & $192\times320$ & $256\times320$ & 0.94\% & 1.50\% & 1.51\% \\
\bottomrule
\end{tabular}
\end{table}

\subsubsection{Bow-shock geometry and stand-off distance}
\label{sec:heg_shock_position}
\begin{figure}[!htb]\centering
\includegraphics[width=\linewidth]{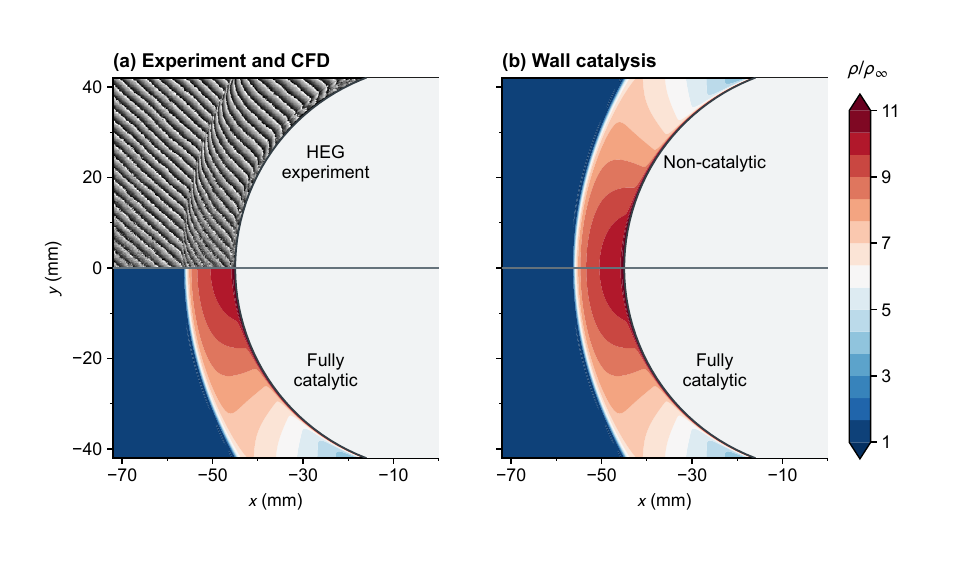}
\caption{HEG 627 optical fringes and normalized density \(\rho/\rho_\infty\). (a) Experimental fringe image from Fig.~4.18 of Pan~\cite{PanSha2010} (upper half) and the present fully catalytic result (lower half). (b) Present non-catalytic (upper half) and fully catalytic (lower half) results. All computed contours use the \(256\times320\) mesh and a common scale with \(\rho_\infty=3.208\times10^{-3}\,\mathrm{kg/m^3}\). The origin is at the cylinder center, and the flow is from left to right.}\label{fig:heg_density}
\end{figure}

Figure~\ref{fig:heg_density}(a) aligns the optical fringes reported by Pan~\cite{PanSha2010,Martinez2002} with the computed cylinder outline for a qualitative comparison of bow-shock geometry. In panel (b), the contours of \(\rho/\rho_\infty\) show nearly the same bow-shock shape for both wall conditions.

For both HEG and ELECTRE, we locate the shock along the stagnation line using the rise in \(T_{\mathrm{tr}}\) from its freestream value to its first post-shock peak. Linear interpolation between adjacent samples gives the positions \(x_{10}\), \(x_{50}\) and \(x_{90}\) at 10\%, 50\% and 90\% of this rise. With \(x\) increasing downstream and the nose at \(x_{\mathrm w}\), the stand-off distance and apparent shock width are
\[
  \Delta=x_{\mathrm w}-x_{50},\qquad
  \delta_{\mathrm{sh}}=x_{90}-x_{10}.
\]

Table~\ref{tab:heg_shock_standoff} compares the HEG stand-off distances. Karl et al.~\cite{Karl2003} used thermal-equilibrium Navier--Stokes equations, a fully catalytic wall and nozzle-reconstructed inflow. Absillis et al.~\cite{Absillis2024DDG} solved the single-fluid, two-temperature Navier--Stokes equations using a direct discontinuous Galerkin (DDG) discretization of the viscous terms. They used Park's five-species chemistry, a 300 K wall and inflow at $T_\infty=T_{v,\infty}=694$ K and $p_\infty=697$ Pa. Their wall catalysis setting is unspecified.

\begin{table}[htbp]\centering
\small
\caption{HEG 627 bow-shock stand-off distance. Both present results use the 50\% temperature rise on the $128\times160$ mesh. Karl et al.\ values are from their Fig.~11~\cite{Karl2003}. The DDG value is estimated from the midpoint of the outer pressure rise in Fig.~7(a) of Absillis et al.~\cite{Absillis2024DDG}. The cylinder radius is $R=45$ mm.}\label{tab:heg_shock_standoff}\smallskip
\begin{tabular}{@{}llrr@{}}\toprule
Source and flow model & Wall treatment and gas chemistry & $\Delta/R$ & $\Delta$ (mm)\\\midrule
Present multi-fluid two-temperature GKS & Fully catalytic, Gupta-based &0.2568&11.55\\
 & Non-catalytic, Gupta-based &0.2570&11.57\\\addlinespace
HEG 627 experiment & &0.264&11.88\\\addlinespace
Karl et al., 2D Navier--Stokes & Fully catalytic, Gupta &0.270&12.15\\
 & Fully catalytic, Dunn--Kang &0.250&11.25\\
 & Fully catalytic, Park &0.220&9.90\\\addlinespace
Absillis et al., two-temperature DDG & Park, catalysis unspecified &$\approx 0.256$&$\approx 11.54$\\\bottomrule
\end{tabular}
\end{table}

The fully catalytic and non-catalytic distances are 2.7\% and 2.6\% below the measured 11.88 mm. Their difference is much smaller than the local sample spacing. The choice of shock marker has a larger effect. The midpoint of the interval with the steepest pressure rise gives 11.14 mm for both walls. Using the same half-rise pressure criterion as for the DDG estimate gives 11.09--11.11 mm, about 0.4 mm below that estimate.

\subsubsection{Surface pressure and heat transfer}
\begin{figure}[!htb]\centering
\includegraphics[width=\linewidth]{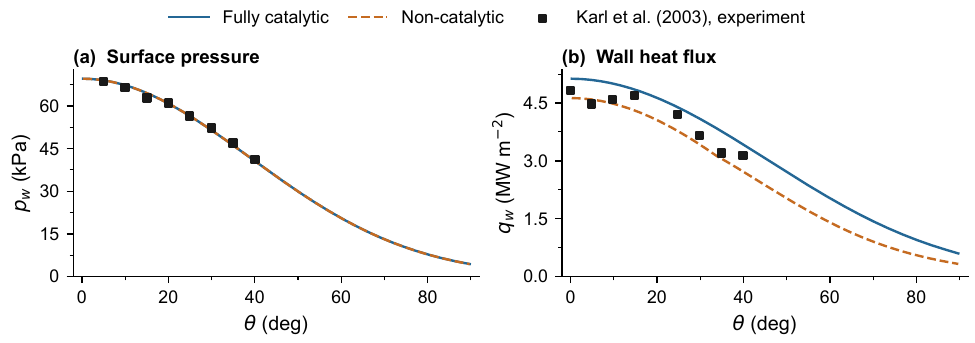}
\caption{HEG 627 (a) mechanical surface pressure and (b) wall heat flux. Both wall conditions use the $128\times160$ mesh. The pressure curves nearly coincide. Black squares denote the supplied HEG 627 experimental data associated with Fig.~10 and Table~4 of Karl et al.~\cite{Karl2003}. The angular coordinate $\theta$ is measured from the stagnation direction.}
\label{fig:heg_pressure}
\end{figure}

Both wall conditions reproduce the experimental level and angular decay of mechanical surface pressure in Fig.~\ref{fig:heg_pressure}. Heating is higher for the fully catalytic result, and most measurements lie within or near the two predictions.

\begin{figure}[!htb]\centering
\includegraphics[width=\linewidth]{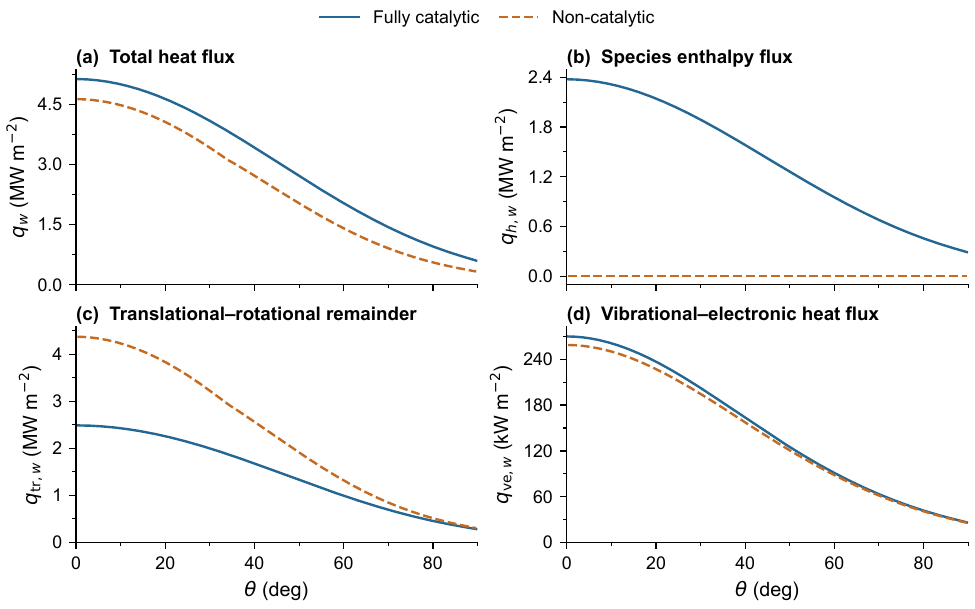}
\caption{Wall heat flux for the two catalytic limits on the same $128\times160$ HEG 627 mesh. (a) Total heat flux, (b) species-enthalpy transport \(q_{h,w}\), (c) translational--rotational remainder \(q_{\mathrm{tr},w}^{\mathrm{rem}}\) and (d) vibrational--electronic heat flux \(q_{\mathrm{ve},w}\). Panels (a)--(c) are in MW/m$^2$ and panel (d) is in kW/m$^2$.}
\label{fig:heg_heat_components}
\end{figure}

In the same-grid comparison (Fig.~\ref{fig:heg_heat_components}), the non-catalytic condition gives zero net wall-normal mass flux for each species, so the species-enthalpy term in Eq.~\eqref{eq:air5_heat_split} vanishes. At $\theta=1^\circ$, full catalysis adds 2.375 MW/m$^2$ of species enthalpy, reduces the translational--rotational remainder by 1.884 MW/m$^2$ and raises vibrational--electronic heating by 0.011 MW/m$^2$. Total heating increases from 4.629 to 5.131 MW/m$^2$ (10.85\%). He et al.~\cite{He2025AerodynamicHeatingModes} reported the same trends in the three contributions for a sphere. The HEG measurements assess the total heat flux.

\subsubsection{Stagnation-line thermal and chemical nonequilibrium}
\begin{figure}[!htbp]\centering
\includegraphics[width=0.49\linewidth]{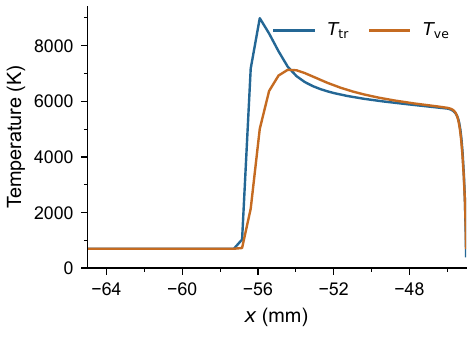}
\caption{HEG 627 stagnation-line translational--rotational temperature $T_{\mathrm{tr}}$ and combined vibrational--electronic temperature $T_{\mathrm{ve}}$ for the fully catalytic solution on the $128\times160$ mesh. The wall is at $x=-45$ mm.}
\label{fig:heg_temperature}
\end{figure}

The stagnation-line profiles use symmetry-adjacent cell values projected onto the cylinder-centred $x$ axis, with the upstream surface at $x=-45$ mm. On the $128\times160$ mesh, $T_{\mathrm{tr}}$ rises at the shock and $T_{\mathrm{ve}}$ rises later. Both temperatures approach one another through the shock layer and fall near the wall (Fig.~\ref{fig:heg_temperature}).

\begin{figure}[!htbp]\centering
\includegraphics[width=\linewidth]{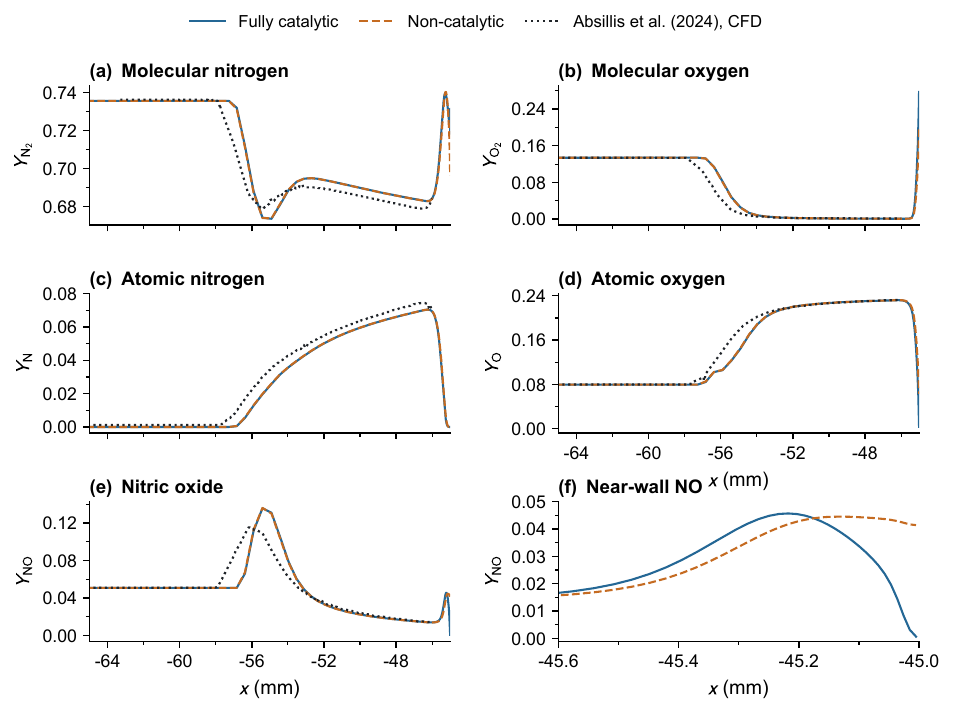}
\caption{HEG 627 stagnation-line mass fractions on the $128\times160$ mesh. Panels (a)--(e) show $\mathrm{N_2}$, $\mathrm{O_2}$, N, O and NO with the CFD reference of Absillis et al.~\cite{Absillis2024DDG}. Panel (f) enlarges the present NO profiles within 0.6 mm of the wall.}
\label{fig:heg_species}
\end{figure}

Figure~\ref{fig:heg_species} compares the two $128\times160$ wall cases with profiles digitized from Fig.~7(c) of Absillis et al.~\cite{Absillis2024DDG}. The reference curves end 1 mm upstream of the wall because their catalysis setting is unspecified. The two present solutions nearly coincide through most of the shock layer and differ mainly near the wall.
\FloatBarrier

The $\mathrm{N_2}$ mass fraction recovers by about 2.1 percentage points from its post-shock minimum, compared with 1.3 in the reference. The peak NO mass fraction is 13.6\% for both wall conditions and 11.5\% in the reference. In both calculations, NO peaks at \(x-x_{\mathrm w}=-10.41\) mm, upstream of the \(\mathrm{N_2}\) minimum at \(-9.91\) mm. At \(-9.91\) mm the exchange reaction \(\mathrm{N_2}+\mathrm{O}\rightleftharpoons\mathrm{NO}+\mathrm{N}\) still consumes \(\mathrm{N_2}\) and produces NO, but NO dissociation already exceeds the combined production of NO by the two exchange reactions. Between \(-9.91\) and \(-9.43\) mm, the \(\mathrm{N_2}+\mathrm{O}\) exchange reaction reverses and the net chemical source of \(\mathrm{N_2}\) becomes positive, consistent with the downstream recovery of its mass fraction.

\begin{figure}[!htbp]\centering
\includegraphics[width=\linewidth]{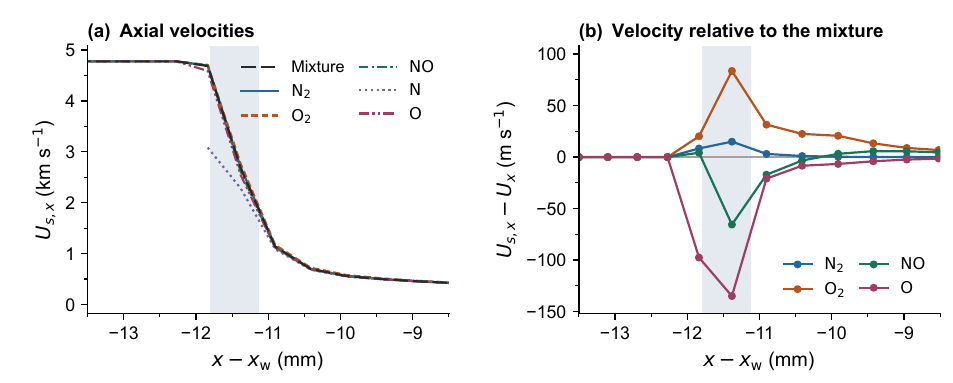}
\caption{HEG 627 stagnation-line velocities in the bow-shock region for the fully catalytic field. (a) Axial species and mixture velocities, showing species values where $Y_s\ge 10^{-5}$. (b) Axial species velocity relative to the mixture for $\mathrm{N}_2$, $\mathrm{O}_2$, NO and O. Symbols mark the original sample positions. Shading in both panels marks the 10--90\% rise in \(T_{\mathrm{tr}}\) on the medium grid (\(128\times160\)).}
\label{fig:heg_species_velocity}
\end{figure}

\paragraph{Species velocity separation and the oxygen mass-fraction shoulder}
The species decelerate at different rates across the captured shock (Fig.~\ref{fig:heg_species_velocity}a). At \(x-x_{\mathrm w}=-11.38\) mm, \(\mathrm{O_2}\) travels 84 m/s faster than the mixture and O travels 135 m/s slower (Fig.~\ref{fig:heg_species_velocity}b). Both signs of drift must occur whenever the axial velocities differ, since the mass average satisfies \(\sum_s Y_s(U_{s,x}-U_x)=0\). Todorova et al.~\cite[Fig.~9]{Todorova2020Diatomic} also found velocity separation across normal shocks in binary \(\mathrm{N_2}\)--\(\mathrm{O_2}\) mixtures.

The separation reflects a competition between differential deceleration and interspecies drag. The pressure contribution to each species acceleration is
\[
 -\frac{\nabla p_s}{\rho_s}
 =-R_s\left(\nabla T_{\mathrm{tr}}+T_{\mathrm{tr}}\nabla\ln\rho_s\right).
\]
For equal logarithmic density gradients, the pressure rise decelerates lighter species more strongly because \(R_s=R_u/M_s\). In the reacting shock layer, these gradients differ and newly formed particles can carry momentum at a velocity different from the species mean (Eq.~\eqref{eq:air5_SM_driving_force}). Thus molar mass alone does not determine the ordering. At the same sample, NO is heavier than \(\mathrm{N_2}\) yet moves more slowly. Drag opposes the differential motion but relaxes it over a finite time (Eqs.~\eqref{eq:air5_drag} and~\eqref{eq:air5_drag_work}).

The O speed deficit peaks within the 10--90\% rise in \(T_{\mathrm{tr}}\) (\(-11.80\) to \(-11.12\) mm) and decreases across its downstream edge, where \(Y_{\mathrm O}\) develops a shoulder (Fig.~\ref{fig:heg_species}d). To quantify this association, we compare the local mass fraction with the species share \(\eta_{s,x}\) of the axial mass flux. The diffusion flux defined in Sec.~\ref{sec:air5_single_fluid_relation} gives
\begin{equation}\label{eq:axial_species_flux_share}
 Y_s=\eta_{s,x}-\frac{J_{s,x}}{\rho U_x},\qquad
 \eta_{s,x}=\frac{\rho_s U_{s,x}}{\rho U_x}.
\end{equation}
A slower species therefore accounts for a larger fraction of the local mass than of the axial mass flux. Between \(x-x_{\mathrm w}=-11.38\) and \(-10.90\) mm, the O speed deficit relative to \(U_x\) falls from \(5.03\%\) to \(1.84\%\). The excess \(Y_{\mathrm O}-\eta_{\mathrm O,x}\) shrinks from 0.51 to 0.19 percentage points. Thus \(Y_{\mathrm O}\) increases by only 0.34 percentage points while \(\eta_{\mathrm O,x}\) increases by 0.66. The decrease in normalized drift accentuates the shoulder. The flux fraction itself also rises more slowly here than in the adjoining intervals. Explaining that change would require a balance of chemical production and axial and transverse transport across the cell faces. 

At $\theta=0.3^\circ$, the NO and O mass fractions in wall-adjacent gas cells decrease from 4.14\% and 6.28\% to 0.071\% and 0.312\% when the wall changes from non-catalytic to fully catalytic. These cell averages describe the near-wall gas. The shock-layer samples do not establish a grid-independent peak drift or relaxation length.
\FloatBarrier
\FloatBarrier
\subsection{ELECTRE}
\subsubsection{Case setup and computational mesh}
\label{sec:electre_setup}
The ELECTRE blunt cone provides a three-dimensional test of wall heating and shock-layer flow at the 293 s flight condition~\cite{Muylaert1992Electre,Hao2016Reentry} (Table~\ref{tab:flow_conditions}). The forebody has a nose radius of 0.175 m, a cone half-angle of \(4.6^\circ\) and an axial length of 2.0 m. The freestream is parallel to the cone axis, so we use a quarter domain with two symmetry planes.

\begin{figure}[!htbp]\centering
\includegraphics[width=\linewidth]{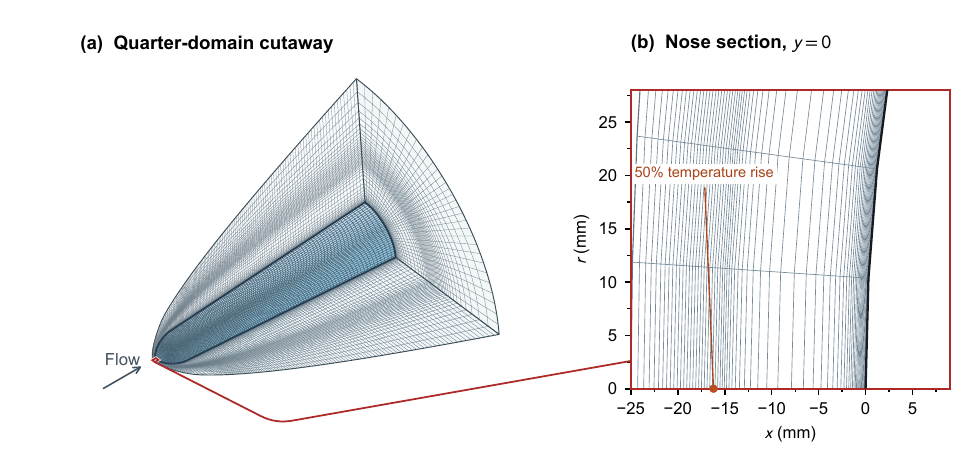}
\caption{Medium ELECTRE mesh (245\,760 cells). (a) The cutaway at the outer inflow surface exposes the wall, both symmetry planes and the outlet mesh. (b) Enlargement of the red-outlined region on the $y=0$ plane. The dot marks the 50\% rise in \(T_{\mathrm{tr}}\) on the stagnation line. The axial origin is at the nose and $r$ is the distance to the axis.}
\label{fig:electre_grid}
\end{figure}

Figure~\ref{fig:electre_grid} shows the medium mesh and the distribution of cells between the bow shock and the nose. All three grids retain three \(16\times16\) patches on the nose surface, 32 azimuthal cells on the cone and the first eight wall-normal layers. The first layer has a nominal height of \(62.7\,\mu\mathrm{m}\) on all grids, giving \(\mathrm{Re}_{\Delta n}\simeq10.0\). The cone has 72, 96 and 120 axial cells, and the domain has 48, 64 and 80 wall-normal cells, for totals of 147\,456, 245\,760 and 368\,640 hexahedra. This study tests the combined effect of refining the cone axially and the outer layers in the wall-normal direction. It does not test sensitivity to the nose-surface resolution or the first-layer height.

All grids use the same thermochemistry, interspecies exchange and DFF reconstruction with hybrid composition limiting.

\subsubsection{Wall heat-flux sensitivity to mesh resolution}
\label{sec:electre_grid_sensitivity}
\begin{figure}[!htbp]\centering
\includegraphics[width=0.68\linewidth]{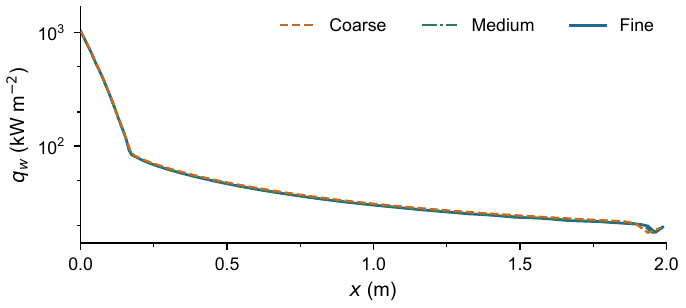}
\caption{ELECTRE wall heat-flux profiles on the coarse, medium and fine grids along the $y=0$ meridian.}
\label{fig:electre_grid_sensitivity}
\end{figure}

Figure~\ref{fig:electre_grid_sensitivity} compares the wall heat-flux profiles on the three meshes. Table~\ref{tab:electre_heat_grid} quantifies the differences between successive grids. The profiles are close over most of the forebody, with larger local differences near the downstream end. For both grid pairs, the maximum local difference occurs at $x\approx 1.94$ m.

\begin{table}[!htbp]\centering
\small
\caption{Relative differences in ELECTRE wall heat flux over the axial range shared by each grid pair. The whole-profile difference is the $L_2$ norm of the difference divided by the norm of the reference profile. The near-stagnation sample is the midpoint of the first wall edge along \(y=0\) on all grids (\(x=0.153\) mm). Local differences are absolute relative differences.}
\label{tab:electre_heat_grid}\smallskip
\begin{tabular}{@{}llrrr@{}}
\toprule
Grid & Reference grid & Whole profile ($L_2$) & Near stagnation & Largest local difference \\
\midrule
Coarse & Medium & 0.87\% & 0.45\% & 7.55\%\\
Medium & Fine & 0.30\% & 0.15\% & 5.57\%\\
\bottomrule
\end{tabular}
\end{table}
\FloatBarrier

\subsubsection{Wall heat flux and flight-data comparison}
\label{sec:electre_heating}
\begin{figure}[!htbp]\centering
\includegraphics[width=\linewidth]{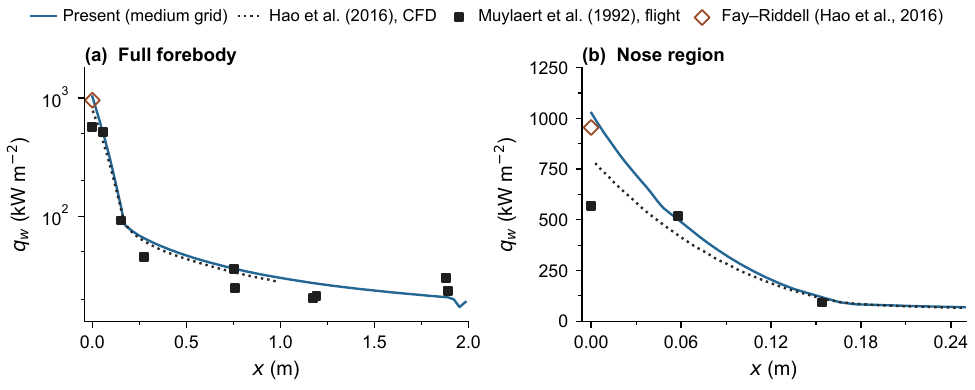}
\caption{ELECTRE wall heat flux on the $y=0$ meridian at 293 s. (a) Full forebody on a logarithmic heat-flux axis. (b) Nose enlargement on a linear axis. Both panels use the same medium-grid solution and reference data. The Grid C Navier--Stokes (NS) curve and the fully catalytic Fay--Riddell estimate (diamond) are from Fig.~2 of Hao et al.~\cite{Hao2016Reentry}. The ten flight measurements (squares) are digitized from Fig.~4 of Wang et al.~\cite{Wang2017Electre} and can be traced to Fig.~11 of Muylaert et al.~\cite{Muylaert1992Electre}.}
\label{fig:electre_wall_heat}
\end{figure}

We use the same medium-grid solution for the flight comparison and the stagnation-line profiles. Figure~\ref{fig:electre_wall_heat} shows strong nose heating and a decrease along the cone in both the present solution and Hao et al.'s Grid C calculation~\cite{Hao2016Reentry}. Grid C uses single-fluid two-temperature Navier--Stokes equations, Gupta five-species chemistry with Arrhenius reverse rates and effective species diffusion. Table~\ref{tab:model_summary} gives the present closures.

At the first wall sample, the predicted heat flux is \(1.027~\mathrm{MW/m^2}\), compared with the fully catalytic Fay--Riddell stagnation estimate of \(0.955~\mathrm{MW/m^2}\)~\cite{FayRiddell1958,Hao2016Reentry}. Species enthalpy transport accounts for 40\% of the heating there. At thermocouple T1 (\(x=3.59\) mm), the interpolated prediction of \(0.985~\mathrm{MW/m^2}\) exceeds the flight estimate of \(0.570~\mathrm{MW/m^2}\)~\cite{Muylaert1992Electre,Wang2017Electre}. Hao et al.~\cite{Hao2016Reentry} also overpredicted nose heating with a fully catalytic wall and suggested that the surface may have been partially catalytic in flight. Muylaert et al.~\cite{Muylaert1992Electre} noted the limitations of the one-dimensional thin-skin approximation for the copper nose and estimated an uncertainty of \(\pm27\%\) at T1 at 293~s. The discrepancy exceeds this range, and the contribution of wall catalysis remains uncertain.

\subsubsection{Temperature relaxation, bow-shock thickness and stand-off distance}
\label{sec:electre_shock_width}
\begin{figure}[!htbp]\centering
\includegraphics[width=\linewidth]{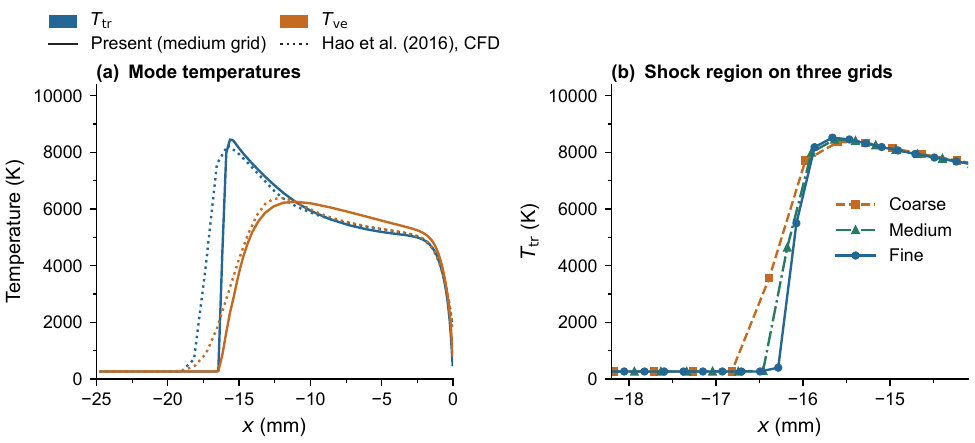}
\caption{ELECTRE stagnation-line temperatures. (a) Medium-grid temperatures (solid) and Grid C CFD from Fig.~3 of Hao et al.~\cite{Hao2016Reentry} (dotted). (b) Comparison of the translational--rotational temperature rise on three grids, with symbols at the native axial sample positions.}
\label{fig:electre_temperature}
\end{figure}

On the medium grid (Fig.~\ref{fig:electre_temperature}a), $T_{\mathrm{tr}}$ peaks at 8457 K at $x=-15.64$ mm, whereas $T_{\mathrm{ve}}$ reaches 6256 K farther downstream at $x=-11.01$ mm. We assign the values in cells adjacent to the axis to the midpoints of their axial edges. In the mesh study (Fig.~\ref{fig:electre_temperature}b), the apparent widths defined in Sec.~\ref{sec:heg_shock_position} are 0.725, 0.476 and 0.351 mm on the coarse, medium and fine grids. Each width is about 1.7 times the distance between adjacent axial samples near the shock (0.42, 0.28 and 0.21 mm, respectively).

Within the captured shock, DFF strongly suppresses the reconstructed gradients, bringing the interface flux close to its first-order inviscid limit. Interspecies exchange, chemical reactions and modal relaxation remain active. The nearly constant width in sample intervals indicates that numerical dissipation and grid spacing largely determine the captured width. A comparison with Grid C therefore cannot establish how accurately either calculation resolves the physical shock structure.

With the nose at \(x=0\), the stand-off distance is \(\Delta=-x_{50}\). The estimate changes by 0.19 mm across the grid family. The fine-grid value, 16.12 mm, lies within Wang et al.'s 15.54--17.24 mm range (Table~\ref{tab:electre_standoff})~\cite{Wang2017Electre}. Their eleven-species Navier--Stokes simulations prescribed freestream composition at the wall, and their shock-location criterion is unspecified.

\begin{table}[!htbp]\centering
\small
\caption{ELECTRE bow-shock stand-off distance. $R=175$ mm. Present results use the midpoint of the stagnation-line $T_{\mathrm{tr}}$ rise. The reference ratios are from Wang et al.~\cite{Wang2017Electre}.}
\label{tab:electre_standoff}\smallskip
\begin{tabular}{@{}llrr@{}}
\toprule
Source & Grid or reaction set & $\Delta/R$ & $\Delta$ (mm) \\
\midrule
Present R2T-GKS & Coarse & 0.0932 & 16.31 \\
 & Medium & 0.0926 & 16.20 \\
 & Fine & 0.0921 & 16.12 \\
\addlinespace
Wang et al., Navier--Stokes & Gupta & 0.09851 & 17.24 \\
 & Dunn--Kang & 0.09232 & 16.16 \\
 & Park 87 & 0.08916 & 15.60 \\
 & Park 91 & 0.08879 & 15.54 \\
\bottomrule
\end{tabular}
\end{table}

\subsubsection{Species profiles and differential deceleration}
\label{sec:electre_species_drift}
\begin{figure}[H]\centering
\includegraphics[width=\linewidth]{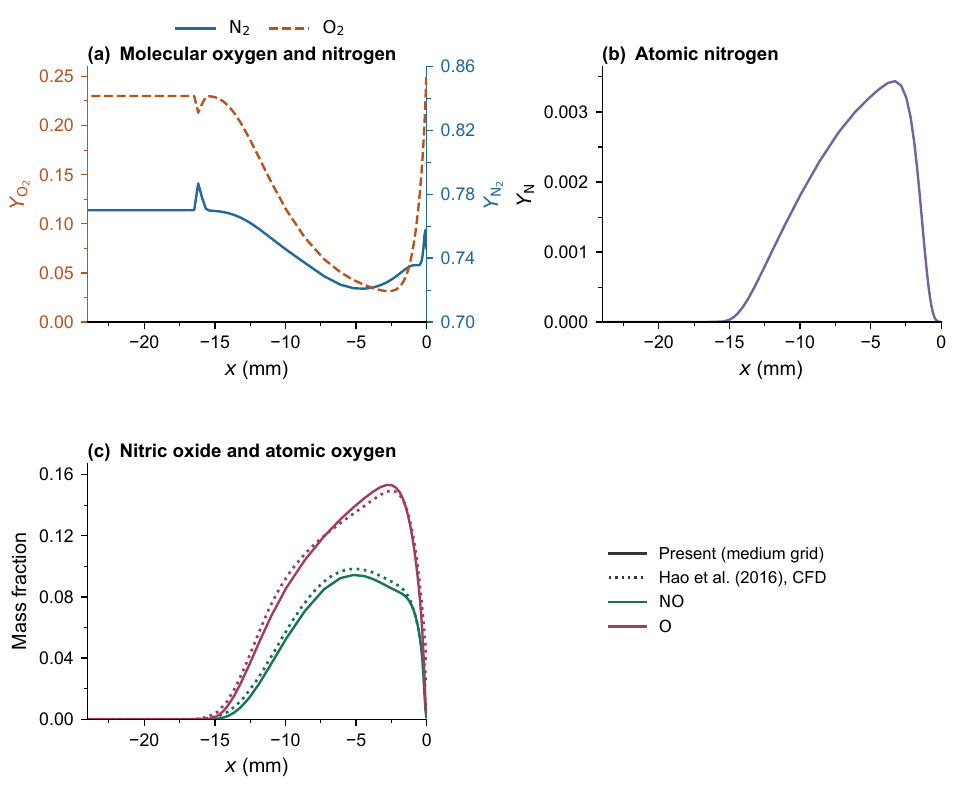}
\caption{ELECTRE stagnation-line mass fractions on the medium grid. (a) $Y_{\mathrm{O}_2}$ on the left axis (dashed) and $Y_{\mathrm{N}_2}$ on the right axis (solid). (b) Atomic nitrogen. (c) Present NO and O profiles (solid) and the corresponding Grid C CFD results (dotted), digitized from Fig.~3 of Hao et al.~\cite{Hao2016Reentry}.}
\label{fig:electre_species}
\end{figure}

On the medium mesh (Fig.~\ref{fig:electre_species}), the NO and O peak mass fractions are 0.094 and 0.153, compared with 0.098 and 0.149 in Hao et al.'s Grid C profiles~\cite{Hao2016Reentry}. Across the captured shock, $Y_{\mathrm{N}_2}$ briefly exceeds its freestream value while $Y_{\mathrm{O}_2}$ drops. The combined NO, N and O mass fraction is $1.7\times10^{-4}$ at this $\mathrm{N}_2$ maximum.

\begin{figure}[!htbp]\centering
\includegraphics[width=\linewidth]{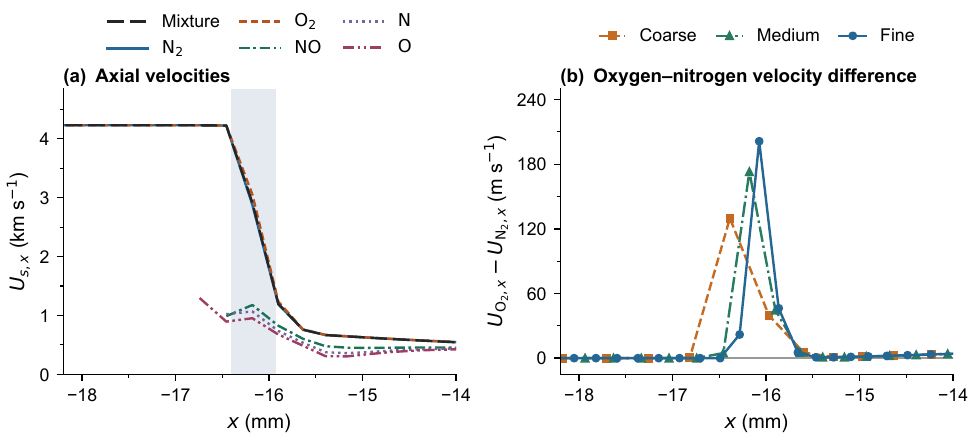}
\caption{ELECTRE stagnation-line velocities in the bow-shock region. (a) Axial mixture and species velocities from the medium-grid flow analysis (245\,760 cells), showing species values where \(Y_s\ge10^{-8}\). Shading in (a) marks the 10--90\% rise in \(T_{\mathrm{tr}}\) on the medium grid. (b) Axial velocity difference \(U_{\mathrm{O}_2,x}-U_{\mathrm{N}_2,x}\) in the three-grid study. Symbols mark the original sample positions.}
\label{fig:electre_velocity}
\end{figure}

At this maximum (\(x=-16.18\) mm), \(\mathrm{N_2}\) travels at 2880 m/s, below the mixture speed of 2917 m/s, while \(\mathrm{O_2}\) travels at 3056 m/s (Fig.~\ref{fig:electre_velocity}a). For a given axial mass flux, a slower species has a higher local density. By Eq.~\eqref{eq:axial_species_flux_share}, \(\mathrm{N_2}\) accounts for \(77.68\%\) of the axial mass flux and \(78.68\%\) of the local mass. Of the 1.68 percentage points by which its mass fraction exceeds the freestream value, 0.68 come from the increase in flux share and 1.00 from the velocity deficit. With the other three species still scarce, the increase in \(Y_{\mathrm{N}_2}\) nearly matches the decrease in \(Y_{\mathrm{O}_2}\).

The peak \(\mathrm{O_2}\)--\(\mathrm{N_2}\) speed difference is 176 m/s in the medium-grid flow analysis (Eq.~\eqref{eq:air5_corrected_flux}). The peak varies with shock resolution (Fig.~\ref{fig:electre_velocity}b).

To distinguish the effects of chemistry and species transport, we evaluated the species mass balance over four consecutive fine-grid cells from the shock front to the peak in \(U_{\mathrm{O}_2,x}-U_{\mathrm{N}_2,x}\). Chemical reactions weakly consume both \(\mathrm{N}_2\) and \(\mathrm{O}_2\) in this region. For each species, the axial and transverse transport contributions relative to the freestream composition nearly cancel. The integrated chemical consumption rates of \(\mathrm{N}_2\) and \(\mathrm{O}_2\) are only 0.12\% and 0.52\% of the magnitudes of their respective net axial transport rates relative to that composition. This balance suggests that differential transport accounts for most of the brief \(\mathrm{N}_2\) enrichment and \(\mathrm{O}_2\) depletion within the captured shock.

\FloatBarrier

\FloatBarrier
\subsection{Apollo AS-202}
\subsubsection{Case setup and computational mesh}
\label{sec:apollo_setup}
The Apollo AS-202 command module tests the scheme on a three-dimensional lifting-entry configuration with strong shoulder heating and a separated afterbody wake. We hold the freestream fixed at the 4800 s trajectory condition~\cite{Wright2006Apollo,Wang2017Electre} (Table~\ref{tab:flow_conditions}). The angle of attack is \(18.4^\circ\). At zero sideslip, we model half of the capsule with a symmetry plane at \(z=0\). The maximum diameter is \(D=3.9116\) m.

\begin{figure}[!htbp]\centering
\includegraphics[width=\linewidth]{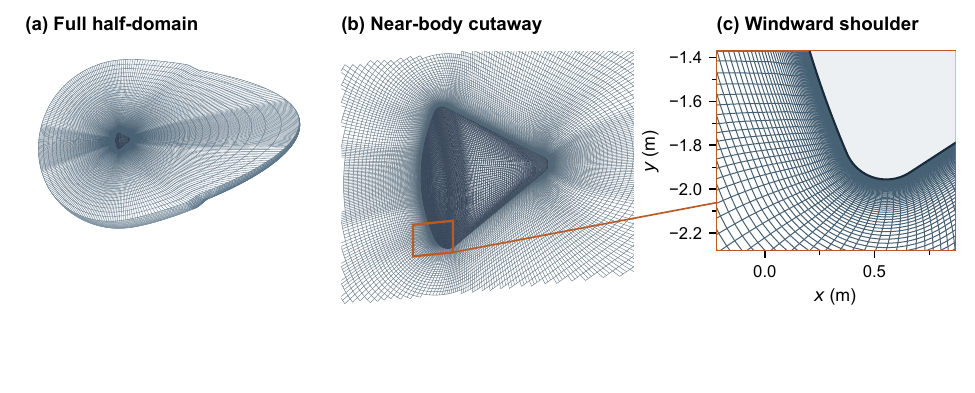}
\caption{Fine Apollo AS-202 mesh (1\,458\,000 cells). (a) Full half domain. (b) Near-body cutaway in the same orthographic view. (c) Enlargement of the boxed windward shoulder region on $z=0$.}
\label{fig:apollo_mesh}
\end{figure}

The coarse, medium and fine meshes contain 347,820, 707,056 and 1,458,000 hexahedral cells, respectively. In the main band of the half domain, the numbers of cells in the streamwise, circumferential and wall-normal directions are \(72\times44\times85\), \(90\times56\times107\) and \(114\times72\times135\), respectively. The totals include the end blocks. All three meshes have a nominal first-layer height of \(0.1896\) mm, giving \(\mathrm{Re}_{\Delta n}\simeq10.0\). Figure~\ref{fig:apollo_mesh} shows the fine mesh. The positive $x$ direction points from the heat shield toward the aft cap.

\subsubsection{Wall heat-flux sensitivity to mesh resolution}
\label{sec:apollo_grid_sensitivity}
\begin{figure}[!htbp]\centering
\includegraphics[width=\linewidth]{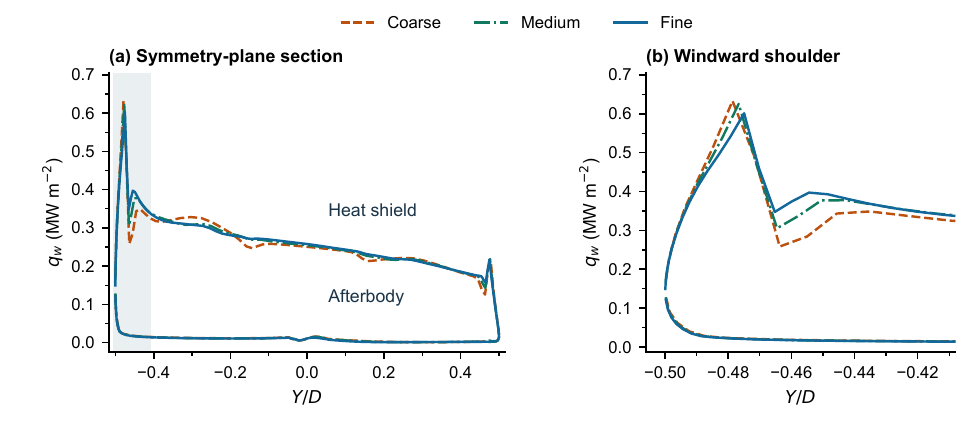}
\caption{Apollo AS-202 wall heat flux on three fully catalytic meshes. (a) Heat shield and afterbody along $z=0$. (b) Enlargement of the shaded windward shoulder region. Curves join wall-face values at the symmetry-plane edge midpoints.}
\label{fig:apollo_wall_grid}
\end{figure}

Figure~\ref{fig:apollo_wall_grid} compares the final sampled symmetry-plane profiles on three grids. Only the coarse grid met all stopping criteria. Some species mass residuals remained above the thresholds on the medium and fine grids, and local afterbody heating continued to vary with iteration.

\begin{table}[!htbp]\centering
\small
\caption{Integrated wall heating rate over the Apollo AS-202 half domain and relative differences between adjacent grids. Each pair uses the finer grid as reference. The profile columns give relative $L_2$ differences on the symmetry plane, using piecewise-constant wall-face values over their common $Y/D$ interval.}
\label{tab:apollo_grid_heat}\smallskip
\begin{tabular}{@{}lrrr@{}}
\toprule
Grid & \shortstack{Half-body heating\\(kW)} & \shortstack{Heat-shield profile\\$L_2$} & \shortstack{Afterbody profile\\$L_2$}\\
\midrule
Coarse & 1737.56 & & \\
Medium & 1761.39 & & \\
Fine & 1772.64 & & \\
\midrule
\multicolumn{4}{@{}l}{\textit{Adjacent-grid relative differences}}\\
Coarse--medium & 1.35\% & 5.92\% & 9.53\%\\
Medium--fine   & 0.63\% & 3.88\% & 9.72\%\\
\bottomrule
\end{tabular}
\end{table}

The difference in integrated heating falls from 1.35\% to 0.63\% with refinement (Table~\ref{tab:apollo_grid_heat}). The heat-shield profile difference also decreases, whereas the afterbody difference remains near 10\%. The first-layer height is fixed, and the differences include residual iteration effects. The small difference in the integrated load therefore does not imply local grid convergence in the wake. We use the finest grid for the remaining analyses to resolve local variations at the shoulder and in the wake.

The peak heat flux at the windward shoulder decreases from 0.633 to 0.625 and 0.601~MW/m$^2$ with refinement. For a similar entry condition, Wang et al.~\cite{Wang2017Electre} obtained approximately 0.27--0.34~MW/m$^2$ with four chemical mechanisms (their Fig.~7). Their single-fluid Navier--Stokes calculations prescribed the surface composition at a supercatalytic wall. Both studies used a wall temperature of 1100~K. The discrepancy exceeds the change across our three grids. Differences in species transport, surface chemistry and discretization prevent us from isolating its cause. No flight calorimeter sampled this peak.
\FloatBarrier

\subsubsection{Shock layer, wake and calorimeter locations}
\label{sec:apollo_flow}
\begin{figure}[H]\centering
\includegraphics[width=\linewidth]{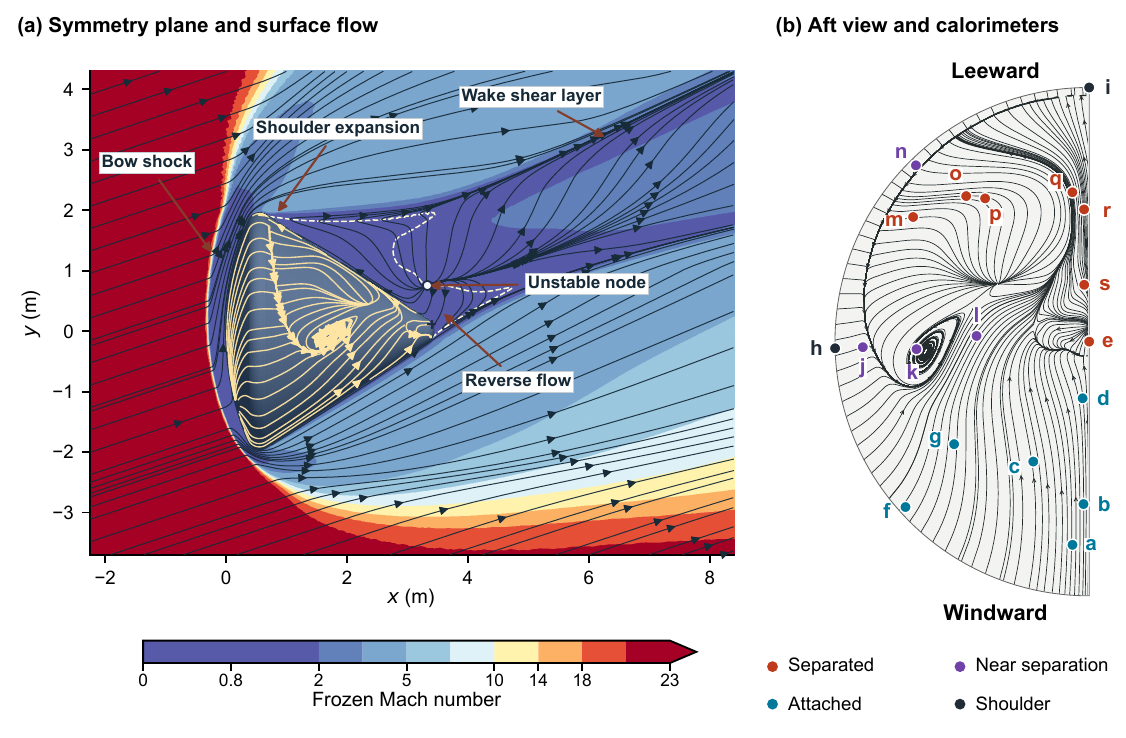}
\caption{Apollo AS-202 on the fine grid. (a) Frozen Mach number and mixture streamlines on $z=0$. The dashed curve marks zero freestream-aligned velocity and the circle marks an unstable node. Gold lines show projected near-wall flow. (b) Calorimeter locations on the gas-side tangential streamlines shown in Fig.~\ref{fig:apollo_tail}. The 19 calorimeters are reflected onto the computed half where necessary and colored by the flow regions identified by Wright et al.~\cite{Wright2006Apollo}.}
\label{fig:apollo_flow}
\end{figure}

Figure~\ref{fig:apollo_flow}(a) shows the fine-grid flow at the end of the sampling window. The gas passes through a detached bow shock and expands around the shoulder. On the leeward side, a shear layer separates the outer stream from the recirculating wake. The largest connected region of negative freestream-aligned velocity at $x>0.7$ m on $z=0$ covers $2.28$ m$^2$ and extends to $x=4.72$ m. The in-plane streamlines diverge from a node at $(3.33,0.76)$ m.

Figure~\ref{fig:apollo_flow}(b) locates $m$, $o$ and $p$ on the flank of the separated region and $q$, $r$ and $s$ near the leeward symmetry line. In contrast, $j$, $k$, $l$ and $n$ lie near the separation line in the classification of Wright et al.~\cite{Wright2006Apollo}. This distinction helps interpret the spatial variation of heating across the afterbody.

\begin{figure}[H]\centering
\includegraphics[width=0.49\linewidth]{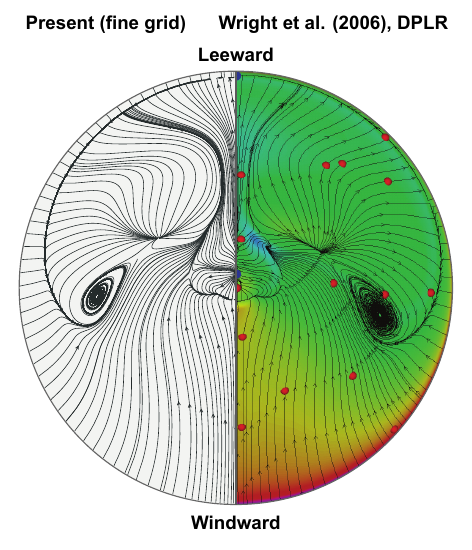}
\caption{Aft view of Apollo AS-202 at 4800~s. Left, gas-side tangential streamlines on the fine grid. Right, DPLR skin-friction lines over the radiative-equilibrium wall temperature field, adapted from Fig.~7(d) of Wright et al.~\cite{Wright2006Apollo}.}
\label{fig:apollo_tail}
\end{figure}

Figure~\ref{fig:apollo_tail} shows similar off-axis turning downstream of the shoulder in the present and DPLR solutions. In the present calculation, the tangential gas velocity has a focus at $(-z,y)=(-1.26,-0.08)$~m. The comparison is qualitative because our streamlines follow the tangential gas velocity next to an isothermal wall, whereas the DPLR lines follow wall shear at radiative equilibrium. Walpot et al.~\cite{Walpot2010Apollo} also found differences in separation-line position among the DPLR, LORE and TAU solutions, particularly on the leeward side.
\FloatBarrier

\subsubsection{Comparison with AS-202 flight calorimetry}
\label{sec:apollo_flight_heat}
\begin{figure}[H]\centering
\includegraphics[width=\linewidth]{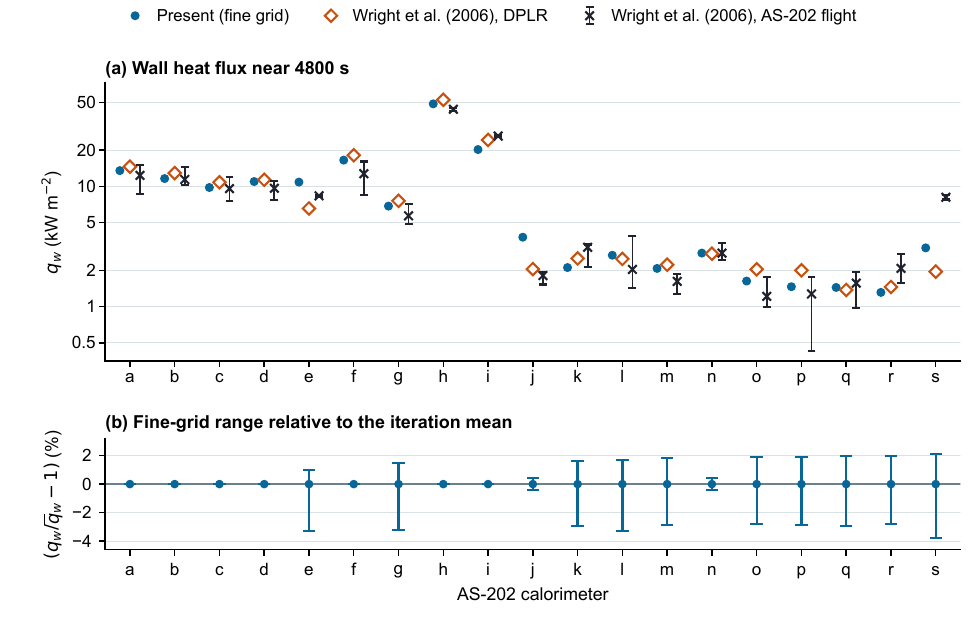}
\caption{Heat flux at the 19 sites in Fig.~\ref{fig:apollo_flow}(b). (a) Blue circles give the fine-grid iteration means. Diamonds show DPLR at 4800 s. Crosses and black bars give the median and range of flight readings from 4790 to 4810 s. Both reference sets are digitized from Fig.~9 of Wright et al.~\cite{Wright2006Apollo}. (b) Blue bars span the sampled fine-grid extrema relative to each local mean.}
\label{fig:apollo_flight_heat}
\end{figure}

We interpolate heat flux from face centers to each calorimeter for nine fine-grid fields over the last 2000 iterations. With local pseudo-time stepping, the trapezoidal mean in Fig.~\ref{fig:apollo_flight_heat} describes solver iterations only. Extending the averaging window from the final 2000 iterations to the final 5000 or 10000 changes the mean absolute error relative to the 19 flight medians by less than 0.004~kW/m$^2$.

The fine-grid range spans 4.7--5.9\% of the local mean at $m$, $o$, $p$, $q$, $r$ and $s$, compared with 0.90\% at $j$ (Fig.~\ref{fig:apollo_flight_heat}b). The six sites vary together over this window, consistent with a change in the recirculating flow across the leeward surface. Comparable ranges also occur at $g$, $k$ and $l$. These variations alone do not establish physical wake unsteadiness. Wright et al.~\cite{Wright2006Apollo} reported oscillating wake vortices at a later trajectory point, around 4850 s.

\begin{table}[H]\centering
\small
\caption{Errors relative to the 19 flight medians in Fig.~\ref{fig:apollo_flight_heat}. Bias is the mean signed difference between prediction and flight median.}
\label{tab:apollo_gauge_errors}\smallskip
\begin{tabular}{@{}lrrr@{}}
\toprule
Method & MAE (kW/m$^2$) & RMSE (kW/m$^2$) & Bias (kW/m$^2$)\\
\midrule
Present, fine-grid mean & 1.67 & 2.46 & $+0.31$\\
Wright et al., DPLR & 1.93 & 2.96 & $+0.75$\\
\bottomrule
\end{tabular}
\end{table}

Across the 19 sites, the fine-grid iteration means give an MAE of 1.67~kW/m$^2$ and an RMSE of 2.46~kW/m$^2$ (Table~\ref{tab:apollo_gauge_errors}). The positive mean bias of 0.31~kW/m$^2$ masks local underpredictions. At $s$, the full sampled range of 2.97--3.15 kW/m$^2$ lies well below the flight median of 8.12 kW/m$^2$. At shoulder site $i$, the predicted mean is 20.23 kW/m$^2$ compared with 26.19 kW/m$^2$ in flight. The differences exceed the observed iteration ranges. Wright et al.~\cite{Wright2006Apollo} used a 227 K freestream and a fully catalytic radiative-equilibrium wall. The present calculation uses a 210 K freestream and a fully catalytic 1100 K wall. The two sets of errors quantify agreement with the same digitized flight data. Differences in the imposed conditions, local mesh sensitivity and digitization uncertainty preclude ranking the solvers from these errors.
\FloatBarrier

\section{Conclusions}
\label{sec:conclusions}

We extended a three-dimensional two-temperature gas-kinetic scheme to reacting air. The scheme advances the mass and momentum of each species and recovers two shared temperatures from the mixture total and vibrational--electronic energies. Interspecies momentum exchange, finite-rate chemistry and vibrational relaxation couple to species transport. The catalytic wall model conserves each element when redistributing the incident mass among the emitted species. Moments of the incident and emitted distributions give the wall fluxes.

A homogeneous reactor test verified the numerical integration of the thermochemical sources. In smooth, nonreacting flow with fast mechanical relaxation, the pairwise drag law recovers Stefan--Maxwell diffusion. In the periodic test, diffusion fluxes developed from rest and approached the Stefan--Maxwell prediction. On 128 cells, the relative \(L_2\) difference from the independently evolved reference was 0.163\%.

The steady binary test revealed a limitation of predicting interface evolution without interspecies drag. A spatially uniform bias in the species mass flux cancels between adjacent faces and can persist even when the mass residual vanishes. For the linearized problem with constant drag, omitting the explicit time increment of the central equilibrium distribution reduced this bias to roundoff. With spatially varying drag, the correction reduced the relative mass-flux error from 8.876\% to 0.136\% on 32 cells.

For the HEG 627 cylinder, full catalysis increased the heat flux at \(\theta=1^\circ\) by 10.85\% relative to a non-catalytic wall. A decrease in the translational--rotational remainder \(q_{\mathrm{tr},w}^{\mathrm{rem}}\) largely offset the increase in species enthalpy transport. Both HEG and ELECTRE showed species velocity separation near the bow shock. In HEG, the shoulder in the atomic oxygen mass fraction coincided with rapid relaxation of the oxygen velocity deficit. In ELECTRE, differential deceleration accompanied a brief enrichment of molecular nitrogen. The peak velocity differences remain sensitive to the numerical resolution of the shock.

For Apollo AS-202, the mean absolute difference between fine-grid iteration means and flight medians was 1.67~kW/m$^2$ across the 19 calorimeters. Between the medium and fine grids, the integrated heating rate over the half body changed by 0.63\%, while the afterbody heat-flux profile differed by 9.72\% in the relative \(L_2\) norm. Mesh resolution and iteration dependence still limit the assessment of local afterbody heating.

Evolving species momenta retains the inertia and finite relaxation time of the relative motion. Matched single-fluid and multifluid calculations could quantify how these effects influence composition and wall heating at fixed chemistry, transport properties and wall conditions. Solving the same multifluid equations with an independent Navier--Stokes discretization would help isolate the effect of the gas-kinetic flux. A separate comparison of macroscopic and kinetic wall treatments could then assess the contribution of the boundary model.

\section*{Acknowledgments}
This work was supported by the National Natural Science Foundation of China (Nos.~12302378 and 92371201), the Funding of National Key Laboratory of Computational Physics, and the Natural Science Basic Research Plan in Shaanxi Province of China (No.~2025SYS-SYSZD-070).

\section*{Data availability statement}
The data supporting the findings of this study are presented in the figures and tables of this article.

\appendix

\section{Thermodynamic functions and reaction rates}
\label{sec:gupta_candidate}
\setcounter{table}{0}
\renewcommand{\theHtable}{appA.\arabic{table}}

\paragraph{Caloric model}
Overbars denote molar quantities. Following Gupta et al.~\cite[Table~IV and Appendix~C]{Gupta1990}, we blend adjacent heat-capacity fits over 800--1200, 5500--6500, 14500--15500 and 24500--25500~K. In each interval \([T_a,T_b]\), the lower and upper fits give
\[
 \bar c_{p,s}^{G}(T)=(1-\alpha)\bar c_{p,s}^{-}(T)+\alpha\bar c_{p,s}^{+}(T),
 \qquad \alpha=\frac{T-T_a}{T_b-T_a}.
\]
We integrate the nonnegative modal heat capacity from \(T_0=300\)~K,
\begin{equation}\label{eq:gupta_regularized_ve}
\begin{aligned}
 \bar c_{p,{\rm tr},s}&=M_s(c_{v,{\rm tr},s}+R_s),\qquad
 \bar c_{v,{\rm ve},s}(T)=\max\{0,\bar c_{p,s}^{G}(T)-\bar c_{p,{\rm tr},s}\},\\
 \bar e_{{\rm ve},s}(T)&=\bar e_{0,s}+\int_{T_0}^{T}\bar c_{v,{\rm ve},s}(\vartheta)\,\ud\vartheta .
\end{aligned}
\end{equation}
Let \(R_u A_{6,s}\) denote the integration constant of the low-temperature enthalpy fit. We set
\[
\begin{aligned}
 \bar e_{0,s}&=\max\{1~\mathrm{J\,mol^{-1}},\,\bar h_s^{G,\circ}(T_0)-R_u A_{6,s}-\bar c_{p,{\rm tr},s}T_0\},\\
 \bar e_{{\rm ref},s}&=\bar h_s^{G,\circ}(T_0)-\bar c_{p,{\rm tr},s}T_0-\bar e_{0,s}.
\end{aligned}
\]
This split preserves the Gupta enthalpy at \(T_0\). All five raw values exceed the lower bound.
For \(T<T_0\) we use
\[
 \bar e_{{\rm ve},s}(T)=\bar e_{0,s}
 \exp\!\left[\frac{\bar c_{v,{\rm ve},s}(T_0)(T-T_0)}{\bar e_{0,s}}\right].
\]
Above 30000~K we extrapolate the modal energy with its endpoint slope.

Gupta et al.~\cite[Table~IV and Appendix~C]{Gupta1990} recommend linear interpolation of the polynomial coefficients across each transition interval. Since \(\alpha\) varies with temperature, differentiating the blended enthalpy introduces an extra term \((\ud\alpha/\ud T)(\bar h_s^+-\bar h_s^-)\) that is absent from the blended heat capacity. To preserve the thermodynamic identities
\[
 \frac{\ud\bar h_s^\circ}{\ud T}=\bar c_{p,s},\qquad
 \frac{\ud\bar s_s^\circ}{\ud T}=\frac{\bar c_{p,s}}{T},
\]
we integrate the same heat capacity, with the nonnegative modal contribution from Eq.~\eqref{eq:gupta_regularized_ve}, to obtain both standard molar quantities,
\begin{equation}\label{eq:gupta_hs}
\begin{aligned}
 \bar c_{p,s}(T)&=\bar c_{p,{\rm tr},s}+\bar c_{v,{\rm ve},s}(T),\\
 \bar h_s^\circ(T)&=\bar h_s^{G,\circ}(T_0)+\int_{T_0}^{T}\bar c_{p,s}(\vartheta)\,\ud\vartheta,\\
 \bar s_s^\circ(T)&=\bar s_s^{G,\circ}(T_0)+\int_{T_0}^{T}\bar c_{p,s}(\vartheta)\,\frac{\ud\vartheta}{\vartheta}.
\end{aligned}
\end{equation}
The two-temperature molar enthalpy is
\[
 \bar h_s=M_sh_s=\bar h_s^\circ(T_{\rm ve})+\bar c_{p,{\rm tr},s}(T_{\rm tr}-T_{\rm ve}) .
\]
VT relaxation in Eq.~\eqref{eq:air5_vib_source} uses the molecular part of the combined mode. Chemical energy transfer includes all five species.

\paragraph{Forward and reverse rates}
Table~\ref{tab:air5_forward} gives the Arrhenius parameters in the units of Eq.~\eqref{eq:air5_progress}. Table~\ref{tab:air5_third_body} specifies the collision partners for reactions 1--4. The forward rates are
\[
 k_r^f(T)=B_r T^{b_r}\exp\!\left(-\frac{\Theta_r}{T}\right).
\]

\begin{table}[H]\centering\small
\caption{Forward rate coefficients from Gupta et al.~\cite[Table~II]{Gupta1990}. With \(T\) in K, the listed \(B_r\) give \(k_r^f\) in \(\mathrm{m^3\,mol^{-1}\,s^{-1}}\).}
\label{tab:air5_forward}
\begin{tabular}{@{}lrrr@{}}
\toprule
Forward channel & \(B_r\) & \(b_r\) & \(\Theta_r\) (K)\\
\midrule
\(\mathrm{O_2+M_1\rightarrow 2O+M_1}\) & \(3.61\times10^{12}\) & \(-1\) & 59400\\
\(\mathrm{N_2+M_2\rightarrow 2N+M_2}\) & \(1.92\times10^{11}\) & \(-0.5\) & 113100\\
\(\mathrm{N_2+N\rightarrow 2N+N}\) & \(4.15\times10^{16}\) & \(-1.5\) & 113100\\
\(\mathrm{NO+M_3\rightarrow N+O+M_3}\) & \(3.97\times10^{14}\) & \(-1.5\) & 75600\\
\(\mathrm{NO+O\rightarrow O_2+N}\) & \(3.18\times10^{3}\) & \(1\) & 19700\\
\(\mathrm{N_2+O\rightarrow NO+N}\) & \(6.75\times10^{7}\) & \(0\) & 37500\\
\bottomrule
\end{tabular}
\end{table}

We compute \(K_{c,r}\) from the standard reaction Gibbs energy using Eq.~\eqref{eq:gupta_hs}. The separate fits in Table~III of Gupta et al.~\cite{Gupta1990} are unused. For \(\nu_{sr}=\nu_{sr}''-\nu_{sr}'\) and \(p^\circ=101325\)~Pa,
\begin{equation}\label{eq:gupta_kc_candidate}
\begin{aligned}
 \Delta_r\bar G^\circ(T)&=\sum_s\nu_{sr}\bigl[\bar h_s^\circ(T)-T\bar s_s^\circ(T)\bigr],\qquad
 \Delta\nu_r=\sum_s\nu_{sr},\\
 K_{c,r}(T)&=\left(\frac{p^\circ}{R_uT}\right)^{\Delta\nu_r}
 \exp\!\left[-\frac{\Delta_r\bar G^\circ(T)}{R_uT}\right].
\end{aligned}
\end{equation}
Here \(K_{c,r}\) has units of \((\mathrm{mol/m^3})^{\Delta\nu_r}\). The collider cancels, so both \(\mathrm{N_2}\) dissociation channels share \(K_c\). Evaluating the reverse rate at \(T_{\rm tr}\) gives
\begin{equation}\label{eq:air5_dissociation_ratio}
 \frac{k_r^f(\sqrt{T_{\rm tr}T_{\rm ve}})}{k_r^b(T_{\rm tr})}
 =K_{c,r}(T_{\rm tr})\,
  \frac{k_r^f(\sqrt{T_{\rm tr}T_{\rm ve}})}{k_r^f(T_{\rm tr})}.
\end{equation}
This ratio equals \(K_{c,r}\) at equal temperatures. Both exchange directions use \(T_{\rm tr}\).

\section{Species moments and transport slopes}
\label{sec:kinetic_moments}
The reconstructed state fixes the six moments of \(g_s\) in Eq.~\eqref{eq:air5_psi},
\begin{equation}\label{eq:gupta_local_gks_state}
 \int\bm\psi_s g_s\,\ud\Xi_s
 =\left(\rho_s,\rho_s\bm U_s,\,
 \rho_s\left[\tfrac12|\bm U_s|^2+c_{v,\rm tr,s}T_{\rm tr}+e_{\rm ve,s}\right],\,
 \rho_se_{\rm ve,s}\right)^T .
\end{equation}
With \(K_{{\rm ve},s}=2e_{{\rm ve},s}/(R_sT_{\rm ve})\) fixed by the caloric mean, averaging with \(g_s/\rho_s\) gives
\begin{equation}\label{eq:retained_modal_moments}
 \langle|\bm\xi_{{\rm ve},s}|^2\rangle_s=2e_{{\rm ve},s},\qquad
 \langle|\bm\xi_{{\rm ve},s}|^4\rangle_s
 =K_{{\rm ve},s}(K_{{\rm ve},s}+2)(R_sT_{\rm ve})^2 .
\end{equation}
The fourth moment closes the kinetic model. The gradient uses \(c_{v,{\rm ve},s}=\ud e_{{\rm ve},s}/\ud T_{\rm ve}\),
\begin{equation}\label{eq:gupta_wall_gradient}
 \nabla(\rho_s e_{{\rm ve},s})=e_{{\rm ve},s}\nabla\rho_s+
              \rho_s c_{v,{\rm ve},s}\nabla T_{\rm ve}.
\end{equation}
The two shared temperature gradients fix the species energy gradients. Let \(\bm W_s^{\rm kin}\) denote the moment vector in Eq.~\eqref{eq:gupta_local_gks_state}. We expand the slopes in the same six weights,
\[
 a_{s,j}=\bm\psi_s^T\bm\alpha_{s,j},\qquad
 A_s=\bm\psi_s^T\bm\alpha_{s,t}.
\]
Define the local moment matrices
\[
 \mathcal M_s=\int\bm\psi_s\bm\psi_s^Tg_s\,\ud\Xi_s,\qquad
 \mathcal N_{s,j}=\int u_j\bm\psi_s\bm\psi_s^Tg_s\,\ud\Xi_s .
\]
Matching the spatial gradients first and then imposing Eq.~\eqref{eq:air5_compatibility} gives
\begin{equation}\label{eq:air5_slope_moments}
 \mathcal M_s\bm\alpha_{s,j}=\partial_{x_j}\bm W_s^{\rm kin},
 \qquad
 \mathcal M_s\bm\alpha_{s,t}=-\sum_{j=1}^3\mathcal N_{s,j}\bm\alpha_{s,j}.
\end{equation}
Both systems use the local \(K_{{\rm ve},s}\) in the velocity moments. The temperature dependence of the modal energy enters the right-hand side through Eq.~\eqref{eq:gupta_wall_gradient}. At the face center we use the gradients of the species states rebuilt at the two shared temperatures.
\bibliographystyle{elsarticle-num}
\renewcommand{\bibfont}{\fontsize{9.4}{11.1}\selectfont}
\bibliography{R2T-GKS}
\end{document}